\documentclass[11pt,letterpaper]{article}
\usepackage[margin=1in]{geometry}
\usepackage{fullpage}
\usepackage{libertine}
\usepackage{amsmath,amssymb,amsthm,mathtools}
\usepackage[T1]{fontenc}
\usepackage{graphicx}
\usepackage{booktabs}
\usepackage{algorithm,algpseudocode,caption}
\usepackage{needspace}
\usepackage{titling}
\usepackage{etoolbox}
\usepackage[
    backend=biber,style=trad-alpha,maxalphanames=4,minalphanames=3,
    doi=false,url=false
]{biblatex}
\DeclareLabelalphaNameTemplate{
    \namepart[use=true,pre=true,strwidth=1,compound=true]{prefix}
    \namepart[compound=true]{family}
}
\DeclareDelimFormat{multicitedelim}{\addcomma\space}
\AtBeginBibliography{\nonfrenchspacing}

\newbibmacro*{publicationlink}[1]{%
    \iffieldundef{doi}
        {\iffieldundef{url}{#1}{\href{\thefield{url}}{#1}}}
        {\href{https://doi.org/\thefield{doi}}{#1}}}
\DeclareFieldFormat{journaltitle}{\usebibmacro{publicationlink}{\mkbibemph{#1}}\isdot}
\DeclareFieldFormat{booktitle}{\usebibmacro{publicationlink}{\mkbibemph{#1}}}
\DeclareFieldFormat[book]{title}{\usebibmacro{publicationlink}{\mkbibemph{#1}}}
\DeclareListWrapperFormat[thesis]{institution}{\usebibmacro{publicationlink}{#1}}
\DeclareFieldFormat{howpublished}{\usebibmacro{publicationlink}{#1}}
\DeclareFieldFormat{eprint:arxiv}{\href{https://arxiv.org/abs/#1}{arXiv:#1}}

\DeclareCiteCommand{\citeas}
    {}
    {\printtext[bibhyperref]{\thefield{postnote}}}
    {}
    {}

\usepackage[dvipsnames]{xcolor}
\definecolor{ReferenceLinkBlue}{HTML}{0055CC}
\definecolor{ReferenceCiteGreen}{HTML}{207F53}
\usepackage[
    pdfstartview=FitH,pdfpagemode=UseNone,colorlinks,
    linkcolor=ReferenceLinkBlue,citecolor=ReferenceCiteGreen,
    urlcolor=ReferenceLinkBlue,filecolor=ReferenceLinkBlue,
    breaklinks
]{hyperref}
\usepackage[capitalize]{cleveref}
\hypersetup{
    pdftitle={Non-Interactive Classical Verification of Quantum Computation in the Plain Model},
    pdfauthor={Zhili Chen, Bin Cheng, Zhan Yu}
}
\renewcommand{\epsilon}{\varepsilon}
\renewcommand{\phi}{\varphi}

\preauthor{\centering\large}
\postauthor{\par}
\predate{\centering}
\postdate{\par}
\numberwithin{equation}{section}
\counterwithin*{ALG@line}{algorithm}

\newcommand{\BQP}{\mathsf{BQP}}
\newcommand{\ndata}{n_{\mathrm{data}}}
\newcommand{\bbE}{\mathbb{E}}
\newcommand{\bbF}{\mathbb{F}}
\newcommand{\bbR}{\mathbb{R}}
\newcommand{\bbZ}{\mathbb{Z}}
\newcommand{\calA}{\mathcal{A}}
\newcommand{\calB}{\mathcal{B}}
\newcommand{\calC}{\mathcal{C}}
\newcommand{\calD}{\mathcal{D}}
\newcommand{\calM}{\mathcal{M}}
\newcommand{\calP}{\mathcal{P}}
\newcommand{\calS}{\mathcal{S}}
\newcommand{\calU}{\mathcal{U}}
\DeclareMathOperator{\Tr}{Tr}
\DeclareMathOperator{\poly}{poly}
\DeclareMathOperator{\negl}{negl}
\DeclareMathOperator{\rank}{rank}
\DeclareMathOperator{\sgn}{sgn}
\DeclareMathOperator{\Span}{span}
\newcommand{\ket}[1]{\lvert #1\rangle}
\newcommand{\bra}[1]{\langle #1\rvert}
\DeclarePairedDelimiterX\ketbra[2]{\lvert}{\rvert}{#1 \delimsize\rangle\!\delimsize\langle #2}
\DeclarePairedDelimiterX\braket[2]{\langle}{\rangle}{#1 \delimsize\vert \mathopen{} #2}
\newcommand{\Setup}{\mathsf{Setup}}
\newcommand{\pk}{\mathsf{pk}}
\newcommand{\sk}{\mathsf{sk}}
\newcommand{\Prove}{\mathsf{Prove}}
\newcommand{\HiddenMeasure}{\mathsf{HiddenMeasure}}
\newcommand{\Verify}{\mathsf{Verify}}

\newtheorem{theorem}{Theorem}
\newcommand{\newsharedtheorem}[2]{%
    \newtheorem{#1}[theorem]{#2}%
    \AddToHook{env/#1/begin}{\crefalias{theorem}{#1}}%
}
\newsharedtheorem{proposition}{Proposition}
\newsharedtheorem{lemma}{Lemma}
\newsharedtheorem{assumption}{Assumption}
\newsharedtheorem{definition}{Definition}
\crefname{assumption}{Assumption}{Assumptions}
\Crefname{assumption}{Assumption}{Assumptions}

\newcommand{\authoremail}[1]{\thanks{\href{mailto:#1}{\fontfamily{lmtt}\selectfont #1}}}
\title{Non-Interactive Classical Verification of Quantum Computation in the Plain Model}
\author{%
    Zhili Chen\authoremail{chen.zhili@u.nus.edu}\qquad
    Bin Cheng\authoremail{bincheng@nus.edu.sg}\qquad
    Zhan Yu\authoremail{yu.zhan@u.nus.edu}\\[0.5em]
    {\normalsize\itshape Centre for Quantum Technologies, National University of Singapore, 117543, Singapore}%
}
\date{}

\begin{document}
\sloppy
\maketitle

\begin{abstract}
Quantum computers can predict the behavior of nature in regimes where classical simulation appears intractable.
The challenge is to verify the underlying computation using a classical proof supplied by the quantum computer itself.
\citeas[Mahadev (SIAM J.\ Comput.\ 2022)]{Mah22} established that a classical verifier can verify any BQP computation by exchanging four classical messages with a single quantum prover.
Whether such verification can be made non-interactive in the plain model under standard cryptographic assumptions has remained open.

We answer this question affirmatively.
We assume only that the learning with errors (LWE) problem for a polynomial modulus is subexponentially hard for quantum computers. The verifier publishes a key before the circuit and input are chosen. The prover sends its answer and proof in one classical message, which the verifier checks with its secret key. 
Both the completeness error and the adaptive soundness error are negligible.
Our construction uses hidden Pauli measurements to estimate the energy of a history state. We show that the expected decoded outcomes of any efficient prover in a single trial are consistent up to negligible error with a common pseudo-state, which need only be nonnegative on stabilizer states. We design a circuit-history test whose energy gap persists under this relaxation. A quantum computer can thus supply a prediction together with a proof that a classical observer can check offline, without a trusted third party or a random oracle.

\end{abstract}

\clearpage
\pdfbookmark[1]{\contentsname}{contents}
\begingroup
\linespread{0.9}\selectfont
\makeatletter
\patchcmd{\l@section}{1.0em}{0.4em}{}{\PackageWarning{toc}{Section spacing unchanged}}
\makeatother
\tableofcontents
\endgroup
\clearpage

\section{Introduction}\label{sec:intro}

Quantum computers allow us to probe quantum mechanics in a regime of high computational complexity.
To test a physical theory, we typically compute a prediction and compare it with the outcome of an experiment.
Even for a one-dimensional spin chain, predicting the statistics of a single-site measurement can be $\BQP$-hard~\cite{NW08}.
Such predictions may be beyond the reach of classical computation, yet a quantum computer can make them efficiently~\cite{Llo96}.
How can we tell whether a discrepancy with experiment falsifies the theory or reveals an error in the quantum computation?
A classical user who delegates a computation to an untrusted quantum server faces a similar difficulty.
In both settings, the quantum device can help a classical observer verify its answer.
This is the goal of \emph{classical verification of quantum computation} (CVQC)~\cite{Aar07,Mah22}, in which an efficient classical verifier checks an arbitrary $\BQP$ computation by exchanging classical messages with a single efficient quantum prover.

Early verification protocols required a verifier with limited quantum capabilities~\cite{ABE10,BFK09,FK17,ABEM17} or two noncommunicating entangled provers~\cite{RUV13}.
Assuming the quantum hardness of learning with errors (LWE), Mahadev~\cite{Mah22} gave a four-message protocol for a classical verifier and a single quantum prover.
Determining how few messages suffice is part of a broader effort in complexity theory to understand interaction as a resource in proof systems.
For CVQC in the plain model, even computational soundness appears to require at least one message from the verifier.\footnote{A constant-round protocol with statistical soundness would imply $\BQP\subseteq\mathsf{AM}$~\cite{FHM18}.
    If the verifier sent no message, a nonuniform prover could hardwire any NO instance and any purported proof into its circuit.
    Thus, even computational soundness against such provers would imply $\BQP\subseteq\mathsf{MA}$.}
A further question is whether this message needs to depend on the computation being verified.
Ideally, the verifier could publish a key before the computation is specified and remain offline until it receives the answer and a proof.
The prover then would not have to maintain quantum coherence while awaiting a challenge.
Alagic et al.~\cite{ACGH20} achieved this form of non-interactive verification in the quantum random oracle model using the Fiat--Shamir transform~\cite{FS87} to derive the challenge.
In the plain model, Gheorghiu et al.~\cite{GGHL26} obtained a two-message protocol whose first message depends on the circuit.
Their protocol relies on quantum indistinguishability obfuscation, for which no construction from standard assumptions is known.
This raises the following question:
\emph{Can we obtain non-interactive classical verification of $\BQP$ in the plain model from standard assumptions?}

We answer this question affirmatively under \emph{subexponential LWE} with polynomial modulus.
This assumption states that nonuniform polynomial-size quantum circuits have subexponentially small distinguishing advantage.
Although stronger than the usual LWE assumption, it is also standard in post-quantum cryptography~\cite{ABFMRS23}.
In our protocol, the verifier publishes a key before the circuit and input are chosen.
It uses its secret key to check a single classical message containing the answer and proof.
Soundness holds even if the prover chooses polynomially many instances and proofs jointly after seeing the public key, provided that the verifier keeps its decisions private.
Our protocol for \emph{hidden Pauli measurements} lets the verifier delegate a measurement without revealing the observable.
This protocol may be of independent interest as a building block for other cryptographic primitives.
We dispense with the challenge by relaxing the requirement that the outcomes be consistent with a single quantum state.
For any efficient prover, the expected decoded outcomes in a single trial agree up to negligible error with the Pauli expectation values of one \emph{pseudo-state}.
A pseudo-state need only be nonnegative on stabilizer states.
In our \emph{circuit-history test}, a correct answer admits a low-energy history state.
For an incorrect answer, even a pseudo-state must have high energy.

\begin{figure}[!t]
    \centering
    \includegraphics[width=\linewidth]{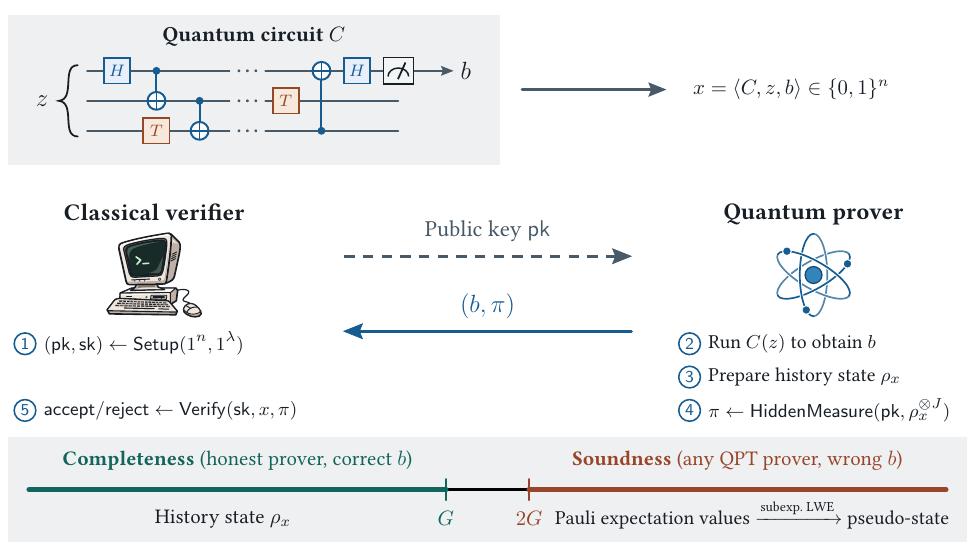}
    \caption{\textbf{Non-Interactive Classical Verification of Quantum Computation.}
    The verifier publishes $\pk$ before $C$ and $z$ are chosen.
    The prover sends the bit $b$ and proof $\pi$ in one message.}
    \label{fig:protocol}
\end{figure}

\Needspace{9\baselineskip}
\subsection{Main results}\label{sec:overview}

A classical verifier delegates a $\BQP$ computation to an untrusted quantum prover.
The prover claims that a quantum circuit $C$ outputs the bit $b$ on input $z$.
We call the claim $x=\langle C,z,b\rangle$ true if $C$ outputs $b$ with probability at least $2/3$ and false if this probability is at most $1/3$.
At setup, the verifier knows only the padded length $n$ of $x$ and the security parameter $\lambda$.

Before presenting our protocol, we state the only computational assumption used in the soundness proof.
For a polynomial modulus $q$, decisional LWE~\cite{Reg09} asks us to distinguish $(A,Av+e\bmod q)$ from $(A,u)$.
Here $A$ has $\kappa$ columns, and entries of $A,v$ and $u$ are sampled independently and uniformly from $\bbZ_q$.
The entries of $e$ are independent discrete Gaussians of width~$\kappa$.

\begin{assumption}[Subexponential LWE, informal version of \Cref{ass:lwe}]\label{inf:lwe}
For some fixed constant $0<\beta<1$, every nonuniform polynomial-size quantum circuit family with classical advice has distinguishing advantage at most $2^{-\kappa^\beta}$ for all sufficiently large $\kappa$.
The bound holds for any polynomial number of LWE samples.
\end{assumption}

\paragraph{Protocol.} We introduce a non-interactive verification protocol in the plain model, as shown in \cref{fig:protocol}.
The basic idea is to encode the computation in a quantum state whose energy certifies the correctness of the claimed output.
Our protocol allows a classical verifier to estimate this energy by delegating Pauli measurements to the prover.

We associate a $5$-local Hamiltonian $S_x$ acting on $s$ qubits with each claim $x$.
If $x$ is true, the prover can prepare a history state and auxiliary registers whose joint energy is at most $G$, where $G>0$ is inverse polynomial in $n$.
If $x$ is false, every quantum state has energy at least $2G$.
The verifier tests one randomly chosen Pauli term of $S_x$ at a time. Each term has a target sign determined by $x$. The lower the energy, the more likely the measurement outcome is to match its target sign.

Before $C$ and $z$ are chosen, the verifier generates a key pair $(\pk,\sk)$ and publishes $\pk$.
The public key contains $J$ classical questions, each hiding the Pauli observable for one trial. Given $C$ and $z$, the honest prover computes $b$ by majority vote over repeated runs of $C$ on $z$.
For each trial, it prepares a fresh copy of $\rho_x$ by appending auxiliary and mask registers to the history state for $x$.
It computes a classical proof $\pi\leftarrow\HiddenMeasure(\pk,\rho_x^{\otimes J})$ and sends $(b,\pi)$ in one classical message.
Using $\sk$, the verifier decodes one sign per reply and accepts if sufficiently many signs match their targets.
The decision of the verifier is not revealed to the prover.

We now state the completeness and soundness guarantees of our protocol.

\begin{theorem}[Non-interactive verification of $\BQP$ computation, informal version of \Cref{thm:main}]\label{inf:main}
Under subexponential LWE with polynomial modulus, every problem in $\BQP$ admits a non-interactive classical verification protocol in the plain model. Both the completeness error and the adaptive soundness error are negligible.
\end{theorem}

For each fixed promised computation, the verifier accepts the honest prover's correct answer with probability at least $1-2e^{-2\lambda}$.
Even if a nonuniform polynomial-size quantum prover chooses $x$ after seeing $\pk$, the probability of accepting a false claim is at most $e^{-2\lambda}+\negl(n+\lambda)$.
Provided that the verifier keeps its decisions private, the prover may jointly submit any polynomial number $q_{\mathrm{use}}$ of claim-proof pairs under a single key.
The probability of accepting even one false claim is then at most $q_{\mathrm{use}}$ times this bound (\cref{thm:main}).

Two difficulties arise in constructing such a non-interactive protocol.
First, how can the verifier choose which measurements to perform before knowing the computation?
Second, how can it certify the measurement outcomes without issuing a challenge to the prover?

\paragraph{Choosing the measurements in advance.}
Write $S_x=\sum_k a_k(x)P_k$, with a separate index for each occurrence of a Pauli observable.
In the ideal energy test~\cite{MNS16,FHM18}, the verifier samples $k$ with probability proportional to $|a_k(x)|$ and accepts if measuring $P_k$ yields $-\sgn(a_k(x))$.
The acceptance probability decreases linearly with the energy.
If $P_k$ and $|a_k(x)|$ are independent of $x$, the verifier can sample $k$ at setup and compute the target sign later.

In the Feynman--Kitaev construction, each propagation term checks that the corresponding gate maps one state of the computation to the next.
Applying this construction directly to $C$ would require the verifier to know its gates at setup.
We instead fix a universal circuit for each padded length $n$.
It takes $x=\langle C,z,b\rangle$ as input and accepts if $C$ outputs $b$ on $z$.
The history state in $\rho_x$ records the steps of this circuit after amplification.
All claims of length $n$ now share the same propagation terms.

Only the input penalties still depend on $x$.
For input qubit $j$, the penalty is the product of a fixed clock projector for time zero and the projector onto the wrong input bit.
The latter is $(I-Z_j)/2$ if $x_j=0$ and $(I+Z_j)/2$ if $x_j=1$.
Flipping $x_j$ reverses the signs of two Pauli terms but leaves all coefficient magnitudes unchanged (\cref{eq:input-penalty}).
The verifier can therefore sample all $J$ measurements using $0^n$ and compute the target signs once it knows $x$.

\paragraph{Soundness without a challenge.}
If the prover knew $k$, it could compute the target sign from $x$ without performing any measurement.
Our protocol for \emph{hidden Pauli measurements} conceals the sampled term from the prover while allowing the verifier to decode a sign for $P_k$ from the prover's reply.
If the expected decoded signs were consistent with all the Pauli expectations of a single quantum state, we could apply the Feynman--Kitaev energy lower bound for false claims.
However, hiding $k$ alone does not guarantee this consistency.
Under \cref{inf:lwe}, we prove a weaker consistency guarantee that suffices for soundness.
For each efficient prover in the single-trial experiment, one \emph{pseudo-state} reproduces the expected decoded signs for all Pauli observables up to negligible error.
A pseudo-state need only be nonnegative on stabilizer states, so a propagation projector can have negative expectation.
Our \emph{circuit-history test} adds projectors that check individual auxiliary registers against prescribed pure states.
These checks limit the negative contributions from propagation and ensure that every pseudo-state has energy at least $2G$ whenever $x$ is false.
Thus, for any fixed false claim, the probability that an efficient prover passes a single trial is below the acceptance threshold by an inverse-polynomial margin.

\Needspace{7\baselineskip}
\subsection{Technical overview}\label{sec:technical-overview}

We first analyze a single trial for a fixed claim $x$.
To prove adaptive soundness in \cref{inf:main}, we then extend this analysis to a prover that sees all $J$ questions before choosing $x$ and can correlate its replies.

\paragraph{Hidden Pauli measurements.}
The verifier's decoding rule depends on the hidden observable, so even a fixed classical reply can yield different signs.
The challenge is to relate the expected outcomes for all observables to a common pseudo-state.

Fix a prover and consider a single trial of $\HiddenMeasure$.
The verifier encodes a Pauli observable $P$ in the public matrices $(A,U)$ and decodes a sign $D_P$ from the reply.
Write $m_P=\bbE[D_P\mid P]$ for the expected outcome when the verifier chooses $P$.
\Cref{prop:hidden} shows that for the honest prover, $m_P$ approximates $\Tr(P\rho)$, where $\rho$ is the reduced state of $\rho_x$ on the $s$ qubits of $S_x$.

For a cheating prover, it is unclear how the decoded expectation values for different observables are related.
For example, what prevents a prover from achieving $m_{Z_1}=m_{Z_2}=1$ and $m_{Z_1Z_2}=-1$?
Such an assignment would give the projector $\ketbra{11}{11}=(I-Z_1-Z_2+Z_1Z_2)/4$ an expectation of $-1/2$.
To rule out such assignments, it suffices to show that the three means are consistent with a joint distribution of signs $u,v$, so that $m_{Z_1}=\bbE[u]$, $m_{Z_2}=\bbE[v]$, and $m_{Z_1Z_2}=\bbE[uv]$.
The expectation of the projector is then $\bbE[(1-u)(1-v)]/4=\Pr[u=v=-1]\ge0$.

The same reasoning applies to every stabilizer projector.
If the decoded means of the stabilizer generators and their products are consistent with a joint distribution of measurement outcomes, the expectation of the projector equals the probability that all generators yield $+1$.
This motivates a relaxation of the usual positivity condition on quantum states.
We call a trace-one Hermitian operator with nonnegative expectation on every stabilizer state a \emph{pseudo-state}.
These operators form the polytope $\Lambda_s$ studied by Zurel, Okay and Raussendorf~\cite{ZOR20}.

Under the subexponential LWE assumption, we associate a single pseudo-state $\widetilde{R}$ with each nonuniform polynomial-size quantum prover in the single-trial experiment.
For every $s$-qubit Pauli $P$, we have
\begin{align}\label{eq:overview-moments}
    \bigl|m_P-\Tr(P\widetilde{R})\bigr| &\le \negl(n+\lambda).
\end{align}

To prove \cref{eq:overview-moments}, we approximate the decoded means within each commuting family by the moments of a joint distribution.
We begin with maximal commuting families generated by $X$-type and $Z$-type operators.
By analogy with Calderbank--Shor--Steane codes~\cite{CS96,Ste96}, we call these families \emph{CSS contexts}.
The $X$ generators flip bits without changing the parities measured by the $Z$ generators.
Thus, measuring these parities preserves the coherence needed for the $X$ measurements.
The honest prover encodes each qubit in the low bit of an integer register, so a unit translation flips that bit.
From one reply, the verifier recovers the parity from the computational basis data and the translation phase from the Fourier basis data.

To analyze a cheating prover, we generate the public matrices for a CSS context without selecting an observable.
From a single reply in this auxiliary experiment, we construct a joint distribution on the generator outcomes.
By \cref{lem:joint}, this distribution reproduces the decoded expectations in the context up to a small statistical error, even for an unbounded prover.
We also need agreement across contexts.
For instance, $Z_1$ should have the same expectation whether measured with $Z_2$ or with $X_2$.
In \cref{lem:hiding}, we use LWE to show that for any efficient prover, changing the context has a negligible effect on the expected outcome of a shared observable.

A commuting family need not lie in a CSS context.
For instance, $X_1Z_2$ and $Z_1X_2$ commute, yet the $X$ part of the first anticommutes with the $Z$ part of the second.
Appending the masks $Y_3Y_4$ and $Y_4Y_5$, respectively, makes every $X$ part overlap every $Z$ part on two qubits.
All these parts now commute, and preparing the extra qubits in the $+1$ eigenstate of $Y$ preserves the expectation values.
The verifier samples each mask at random without knowing which commuting family the proof will use.
The coupling in \cref{lem:embedding} gives any such family a common CSS context while preserving products and each mask's distribution.

These joint distributions let us bound the expectation of every stabilizer projector.
Since a stabilizer group may contain Paulis absent from $S_x$, we use the means $m_P$ for all $s$-qubit Paulis.
Inverting the Pauli expansion gives a Hermitian operator $R$ with $\Tr(PR)=m_P$ and $\Tr R=m_I=1$.
Let $\delta_0$ bound the error in reproducing each expectation by a joint distribution.
Averaging over the stabilizer group of any stabilizer state $\ket{\phi}$ gives $\bra{\phi}R\ket{\phi}\ge-\delta_0$.
Adding $\delta_0 I$ restores nonnegativity on stabilizer states.
Since $\Tr I=2^s$, normalizing $R+\delta_0 I$ to obtain $\widetilde{R}$ changes each Pauli expectation value by at most $2^s\delta_0$.
The LWE distinguishing advantage contributes to $\delta_0$.
Since $s$ is fixed before we choose the LWE dimension, we can make the distinguishing advantage small enough to offset the factor $2^s$.

\paragraph{A circuit-history test for pseudo-states.}
For a fixed instance $x=\langle C,z,b\rangle$, \cref{eq:overview-moments} implies that $\sum_k a_k(x)m_{P_k}$ approximates $\Tr(S_x\widetilde{R})$ up to negligible error, since $\sum_k|a_k(x)|$ is polynomially bounded.
To certify the correctness of $b$, we must therefore rule out low energy even for pseudo-states when $b$ is incorrect.
Adding tests on auxiliary registers to the Feynman--Kitaev Hamiltonian~\cite{KSV02,KKR04} gives the following result.

\begin{proposition}[Informal version of \Cref{prop:history}]\label{inf:history}
Given a $\BQP$ decision circuit, one can efficiently compute an inverse-polynomial bound $G>0$ and the Pauli expansion of a $5$-local Hamiltonian $S_x$ for each input $x$.
On YES instances, an efficient quantum prover can prepare a state of energy at most $G$.
On NO instances, every pseudo-state has energy at least $2G$.
\end{proposition}

To see why the extra tests are necessary, consider the propagation term for a single $\pi/8$ gate.
The unary clock states immediately before and after the gate differ in one qubit.
On input $\ket{1}$, the gate contributes a phase $e^{i\pi/4}$.
The propagation term on the clock qubit then projects onto $(\ket{0}-e^{i\pi/4}\ket{1})/\sqrt{2}$.
On the pseudo-state $(I+X+Y)/2$, this projector has expectation $(1-\sqrt{2})/2$.
Such a negative contribution could cancel the penalty for a rejecting output.

Even zero propagation penalty need not imply equal probabilities for consecutive times.
For input $\ket{0}$, the gate acts trivially, so the projector is $\ketbra{-}{-}$ with $\ket{\pm}=(\ket{0}\pm\ket{1})/\sqrt{2}$.
The pseudo-state $(I+X+Z)/2$ gives this projector expectation zero, yet the clock reads the earlier time with certainty.
Its off-diagonal entry in the $\{\ket{+},\ket{-}\}$ basis is $1/2$.
For a quantum state, Cauchy--Schwarz would force this entry to vanish along with the penalty.

To limit the negative contribution of a propagation projector, we test an auxiliary state for each vector $\ket{u}$ in an orthonormal basis of its range.
The honest prover prepares $M$ copies of $\ket{\overline{u}}$, the complex conjugate of $\ket{u}$ in the computational basis.
We add the projector $I-\ketbra{\overline{u}}{\overline{u}}$ averaged over these $M$ auxiliary registers.
Each summand annihilates the target state and acts on at most five qubits.
Since the fixed circuit determines the target states, the verifier can sample the Pauli terms at setup.

How can a test on a single auxiliary register constrain the history?
By \cref{eq:overview-moments}, the same pseudo-state reproduces the decoded Pauli expectations on the history and all auxiliary registers up to negligible error.
Every joint stabilizer projector on these registers must therefore have nonnegative expectation in this pseudo-state, even though the verifier tests the registers separately.
In the proof, we use the stabilizer projector onto the Bell state $\ket{\Phi}=d^{-1/2}\sum_{j=0}^{d-1}\ket{j,j}$ on the local history register of dimension $d$ and one auxiliary register.
For any $\ket{\psi}$ on the local history register,
\begin{align}\label{eq:overview-bell}
    \bra{\Phi}\bigl(\ket{\psi}\otimes\ket{\overline{u}}\bigr)
        &= d^{-1/2}\braket{u}{\psi}.
\end{align}
With an independent copy of $\ket{\overline{u}}$, this projection implements the effect $\ketbra{u}{u}/d$~\cite{BRLG13}.
In that case $\ketbra{u}{u}$ must also have nonnegative expectation on the history.

A dishonest prover may correlate the auxiliary registers with the history.
We multiply the average Bell expectation over the $M$ pairings by $d$ and compare it with the expectation of $\ketbra{u}{u}$ on the history.
In \cref{lem:bell} we bound the squared difference by $2d$ times the average auxiliary energy for $u$ plus $d(d-1)/M$.
Write $\epsilon_u$ for the square root of this bound.
Since the rescaled average is nonnegative, each range vector contributes at least $-\epsilon_u$ to the propagation energy.

To offset this loss, we give the auxiliary test for $\ket{u}$ weight $2wd$, where $w>0$.
Its contribution to the score is $w\epsilon_u^2-wd(d-1)/M$.
The quadratic term dominates the linear loss once $\epsilon_u>1/w$, and $w\epsilon_u^2-\epsilon_u\ge-1/(4w)$ for all $\epsilon_u$.
By choosing $w$ large enough and then increasing $M$, we can make the total possible cancellation small.
Low total energy then forces both the approximation errors and the output penalty to be small.

The second example shows why we must also control off-diagonal blocks.
A small expectation of $\ketbra{u}{u}$ controls only the trace of the corresponding diagonal block.
If we leave the remaining history qubits unmeasured, Bell postselection gives a stabilizer-positive operator on those qubits.
In \cref{lem:bell} we show that the rescaled average of these operators approximates the entire block to within $3\epsilon_u$ in operator norm.
By the $3$-design property of stabilizer states~\cite{KG15}, the operator norm of this average is at most a constant times its trace.
We include auxiliary tests for superpositions of $\ket{u}$ with other basis vectors so that polarization isolates the off-diagonal blocks in \cref{lem:polarization}.

The resulting bounds imply that at low energy the clock is nearly uniform and the overlap with the correct computation changes little at each step.
Thus, the input test forces appreciable overlap with the correct initial state, and this overlap persists to the final time.
On a NO instance, the amplified circuit rejects with high probability, contradicting a small output penalty (\cref{sec:propagation}).

The energy gap in \Cref{inf:history} determines the acceptance threshold for the protocol in \cref{fig:protocol}.
The verifier estimates the energy from the fraction of successful tests and accepts if the estimate is at most $3G/2$.
For the honest prover, the trials are independent, so completeness follows from Hoeffding's inequality~\cite{Hoe63}.

A cheating prover can choose $x$ after seeing $\pk$ and correlate all its replies.
A bound on each trial alone gives no concentration guarantee.
In \cref{sec:threshold}, we compare the test outcomes with independent Bernoulli variables by replacing one outcome at a time.
For a fixed NO instance $x$, a replacement matters only when the prover outputs $x$ and the other trials fall one success short of acceptance.
The reduction can detect this event without knowing the secret key for the trial being replaced.
\Cref{lem:weighted} extends the single-trial analysis to bound the joint probability of this event and success in that trial.
This gives a soundness error of at most $e^{-2\lambda}+\negl(n+\lambda)$.

\subsection{Related work}\label{sec:related}

\Cref{tab:comparison} compares single-prover protocols for $\BQP$.
In a two-message protocol, only the prover's reply remains online if the verifier can send its first message before the circuit and input are chosen.

\begin{table}[!htb]
    \centering
    \caption{\textbf{Single-prover CVQC.}
    We count only messages sent after any instance-independent setup.
    Here, QROM stands for quantum random oracle model and qiO for quantum indistinguishability obfuscation.}
    \label{tab:comparison}
    \small
    \renewcommand{\arraystretch}{1.2}
    \begin{tabular*}{\linewidth}{@{\extracolsep{\fill}}llll@{}}
        \toprule
        \textbf{Reference} & \textbf{Interaction} & \textbf{Model} & \textbf{Assumption} \\
        \midrule
        Mahadev~\cite{Mah22} & 4 messages & Plain & LWE \\
        Chia et al.~\cite{CCY20} & 2 messages & QROM & LWE \\
        Alagic et al.~\cite{ACGH20} & 1 message (non-interactive) & QROM & LWE \\
        Gheorghiu et al.~\cite{GGHL26} & 2 messages & Plain & qiO \\
        Mantri~\cite{MantriRO26} & 1 message (non-interactive) & QROM & None \\
        \midrule
        \textbf{This work} & \textbf{1 message (non-interactive)} & \textbf{Plain} & \textbf{Subexponential LWE} \\
        \bottomrule
    \end{tabular*}
\end{table}

\paragraph{Interaction and setup.}
Mahadev's four-message protocol~\cite{Mah22} uses a challenge to enforce measurements on a committed state.
The verifier sends keys that hide the measurement bases.
After the prover commits, the verifier chooses at random whether to test the commitment or request measurement outcomes.

Alagic et al.~\cite{ACGH20} and Chia, Chung and Yamakawa~\cite{CCY20} independently reduced the exchange to two messages in the quantum random oracle model.
Both constructions use parallel repetition and derive the challenge from the transcript via the Fiat--Shamir transform~\cite{FS87}.
Alagic et al.~\cite{ACGH20} also made the first message independent of the instance, leaving a single online message.
Their verifier chooses random measurement bases during setup.
Once the instance is known, it samples Hamiltonian terms and checks which are compatible with those bases.
Our verifier samples the terms themselves during setup because the instance affects only the signs of their coefficients.
Our measurement protocol dispenses with the challenge and requires no random oracle.

Gheorghiu et al.~\cite{GGHL26} give a privately verifiable two-message protocol in the plain model.
Their verifier must know the circuit to prepare its first message.
They use quantum indistinguishability obfuscation to hide the computation up to circuit shape.
No instantiation of this primitive is known under standard cryptographic assumptions, and even the construction of its classical counterpart in~\cite{JLS26} relies on subexponential LWE.

\paragraph{Public and private verification.}
Using obfuscation of null quantum circuits together with classical cryptographic primitives, Bartusek and Malavolta~\cite{BM22} obtained publicly verifiable non-interactive arguments for QMA in the common reference string model with non-adaptive soundness.
Mantri~\cite{MantriRO26} gives a publicly verifiable one-message argument for $\BQP$ in the quantum random oracle model without any additional hardness assumption.
In our protocol, the verifier generates its own keys and verifies proofs privately.

\paragraph{Certifying Pauli measurements.}
Post hoc verification~\cite{FHM18} reduces the correctness of a claimed circuit output to the ground energy of a local Hamiltonian.
A correct claim admits a low-energy history state, whereas every state has high energy for an incorrect claim.
In the single-prover protocol of Morimae and Fitzsimons~\cite{FHM18}, the verifier receives a quantum state and estimates its energy using single-qubit measurements in the standard and Hadamard bases.
Such measurements suffice to verify arbitrary quantum proofs~\cite{MNS16}.
Mahadev~\cite{Mah22} used noisy trapdoor claw-free functions~\cite{BCMVV18} to delegate measurements to a single quantum prover.

In a one-round protocol for two noncommunicating entangled provers, Grilo~\cite{Gri19} combined the Pauli braiding test of Natarajan and Vidick~\cite{NV17} with an energy test.
Natarajan and Zhang~\cite{NZ23} obtained single-prover verification of $\BQP$ using a variant of the Pauli braiding test and the compiler of Kalai et al.~\cite{KLVY23}.
For each efficient prover, we show that the expected decoded outcomes in a single trial agree up to negligible error with the Pauli expectation values of one pseudo-state.
This suffices because our circuit-history test has an energy gap even for pseudo-states.

\paragraph{Adaptive soundness.}
Our prover may choose its statement after seeing the public key.
Barhoush et al.~\cite{BMNY26} study non-interactive verification with this soundness requirement for QMA.
For a QMA language and verifier admitting a subexponential QMA--QCMA gap problem, they rule out quantum black-box reductions of soundness to falsifiable assumptions.
In our construction for $\BQP$, the classical instance fixes the entire initial state of the computation.
The honest prover can generate a proof from the public key and a YES instance alone.

\subsection{Discussion}\label{sec:discussion}

Our approach to non-interactive verification places a weaker requirement on the measurement protocol and a stronger one on the circuit-history test.
We require only that the decoded Pauli expectation values be consistent with a pseudo-state, so the test must remain sound even when this operator has negative eigenvalues.
Combining hidden Pauli measurements with tests on auxiliary registers yields non-interactive classical verification of $\BQP$ in the plain model from subexponential~LWE.

It remains open whether standard post-quantum LWE suffices for the same result.
This assumption requires only negligible distinguishing advantage.
Our polynomial-time reductions use a subexponentially small advantage to offset two losses.
The pseudo-state correction costs a factor of $2^s$ (\cref{eq:correction}).
Summing over statements costs a factor of $2^n$ (\cref{eq:threshold}), which disappears if the statement is fixed before setup.

For our score, \cref{app:precision} reduces the first loss to $2^{\ndata/2}$ up to polynomial factors, where $\ndata$ counts the data qubits.
Given only approximate consistency within each commuting Pauli family, the square-root dependence on dimension in the underlying norm bound is optimal (\cref{app:sharpness}).
Can we exploit the structure of $S_x$ to prove the NO-instance energy bound with only a polynomial loss in precision?

It is interesting to apply our hidden measurement protocol to other cryptographic primitives.
For example, in the scheme of Gunn et al.~\cite{GKNV25}, a sender commits classically to a quantum state.
The receiver can then ask the sender to open each qubit in the $X$ or $Z$ basis.
Informally, \emph{binding} requires that, for any opening strategy accepted with overwhelming probability in every basis, the opening statistics be computationally indistinguishable from those obtained by measuring a single quantum state fixed at the time of commitment.
A natural extension would let the receiver learn the outcome of a Pauli measurement on the committed state without revealing the observable to the sender.
The challenge in using $\HiddenMeasure$ for this purpose is to preserve binding.
\Cref{eq:overview-moments} guarantees consistency only with a pseudo-state.
For example, the one-qubit pseudo-state $(I+X+Z)/2$ predicts the outcome $+1$ with certainty for both $X$ and $Z$.
The only qubit state that yields $+1$ with certainty for $Z$ is $\ket{0}$, for which measuring $X$ gives a uniformly random outcome.
Can we strengthen $\HiddenMeasure$ to bind the sender to a single quantum state while keeping the receiver's choice of observable private?

Finally, \cref{thm:main} allows the verifier to check polynomially many proofs under one key as long as it keeps its decisions private.
Even a request to repeat a delegated computation may reveal to the server that the verifier rejected its previous proof.
Our reduction can run the prover given only the public key and apply the soundness bound to each submission separately.
If later submissions depend on earlier decisions, this reduction would also have to simulate those decisions without the secret key.
Can we achieve the same soundness guarantee when the prover learns each decision before choosing its next statement and proof?

\paragraph{AI disclosure.} 
We used GPT 6.3 Astra to assist with brainstorming ideas, exploring proof strategies, writing proofs and preparing manuscript. 
The authors take full responsibility for every claim, proof, and citation in it.

\paragraph{Acknowledgements.}
Z.C., B.C. and Z.Y. acknowledge the support by the CQT Young Researcher Career Development Grant.

\section{Preliminaries}\label{sec:preliminaries}

\subsection{Classical verification of BQP}\label{sec:model}

Let $L=(L_{\mathrm{YES}},L_{\mathrm{NO}})$ be a promise problem in $\BQP$.
Fix a polynomial-time uniform decision circuit family over the Hadamard and controlled-NOT gates together with the $\pi/8$ gate.
On input $x$ the circuit accepts with probability at least $2/3$ for $x\in L_{\mathrm{YES}}$ and at most $1/3$ for $x\in L_{\mathrm{NO}}$.
Let $n=|x|\ge1$ denote the instance length and $\lambda\ge1$ the security parameter.
Write $l=n+\lambda$.
A nonnegative function of $l$ is negligible if it is eventually smaller than $l^{-c}$ for each constant $c>0$.
When stating that the completeness and soundness errors are negligible in $l$, we take $\lambda=\omega(\log l)$.
In asymptotic bounds, logarithmic factors are understood to be at least one.

\begin{definition}[Non-interactive argument with private verification]\label{def:argument}
For a fixed circuit family, the verifier runs a randomized classical algorithm $(\pk,\sk)\leftarrow\Setup(1^n,1^\lambda)$ before the instance is chosen.
It publishes $\pk$ and keeps $\sk$ secret.
Both keys include the public parameters.
On a public instance $x\in\{0,1\}^n$, the quantum algorithm $\Prove(\pk,x)$ sends a single classical string $\pi$.
The verifier computes the bit $\Verify(\sk,x,\pi)$ classically and keeps it private.
All three algorithms run in time $\poly(l)$.
\end{definition}

Completeness bounds the probability of rejection for each fixed YES instance and an honest proof.
For adaptive soundness, a nonuniform polynomial-size quantum prover receives $\pk$ and outputs a pair $(x^*,\pi^*)$.
It succeeds if $x^*\in L_{\mathrm{NO}}$ and the verifier accepts $\pi^*$ for $x^*$.
The verifier rejects statements of the wrong length.
Nonuniformity allows classical advice.
The verifier generates its own keys, with no trusted third party or random oracle.

\subsection{Learning with errors}\label{sec:lwe}

We use a decisional form of Regev's learning with errors problem~\cite{Reg09}.
For an integer modulus $q$, write $\bbZ_q=\bbZ/q\bbZ$.
A discrete Gaussian of width $b>0$ assigns mass proportional to $\exp(-\pi j^2/b^2)$ to $j\in\bbZ$.
For a fixed circuit family, the verifier chooses the LWE dimension $\kappa$ from $n$ and $\lambda$ alone.
We write $d_{\mathrm{TV}}$ for total variation distance, half the sum of the absolute differences of the probability masses.

\begin{assumption}[Subexponential decisional LWE]\label{ass:lwe}
Fix a rational constant $0<\beta<1$.
For each integer $\kappa\ge 2$, put $h=16\lceil\log_2\kappa\rceil$ and $q=2^h$.
For any polynomial sample count $m=m(\kappa)$, draw $A\in\bbZ_q^{m\times\kappa}$ uniformly.
Independently draw uniform vectors $v\in\bbZ_q^\kappa$ and $u\in\bbZ_q^m$.
Let $e\in\bbZ^m$ have independent discrete Gaussian coordinates of width $\kappa$, independent of these variables.
Fix any polynomial size bound $p$.
For all sufficiently large $\kappa$, every nonuniform quantum circuit $\calA$ of size at most $p(\kappa)$, including classical advice, satisfies
\begin{align}\label{eq:lwe}
    \left|\Pr[\calA(A,Av+e\bmod q)=1] -\Pr[\calA(A,u)=1]\right| &\le\epsilon_{\mathrm{LWE}}=2^{-\kappa^\beta}.
\end{align}
\end{assumption}

Mahadev's LWE instantiation uses a superpolynomial modulus-to-noise ratio~\cite{Mah22}.
Here, this ratio is polynomial.
As in~\cite[Section~1.1]{JLS26}, the term \emph{subexponential} refers to the bound on the distinguishing advantage.
The advice convention must agree on both sides of the reduction.
For example, the proof covers provers with polynomial-size quantum advice under the corresponding LWE assumption with quantum advice.

\subsection{Pauli operators and stabilizer states}\label{sec:pauli}

We use the binary representation of the Pauli group and the stabilizer formalism~\cite{Got97}.
Binary vectors are columns.
On a computational basis vector $\ket{b}$, the operator $X$ flips the bit and $Z$ multiplies the vector by $(-1)^b$.
Set $Y=iXZ$.
For a binary vector $a$, the string $X^a$ applies $X$ at the positions where $a$ is one.
We use the same convention for $Y$ and $Z$.
In dimension $d=2^k$, write $\calP_d=\{I,X,Y,Z\}^{\otimes k}$ and choose the Hermitian representatives
\begin{align}\label{eq:pauli}
    P(a,b)&=i^{\sum_j a_j b_j}X^a Z^b,\qquad k(a,b)=a^\top b\bmod 2.
\end{align}
The exponent of $i$ uses the integer sum.
The value $k(a,b)$ records its parity.
Two labels $(a,b)$ and $(a',b')$ commute precisely when their symplectic product $a^\top b'+a'^\top b$ vanishes in $\bbF_2$.

A \emph{context} consists of commuting Paulis and their products, with signs fixed by matrix multiplication.
A joint outcome assigns signs multiplicatively and respects scalar relations, including the sign of $-I$.
A \emph{CSS context} on $N$ qubits is specified by a binary subspace $C\subseteq\bbF_2^N$ and has the form
\begin{align}\label{eq:css}
    \calC(C)&=\{X^\ell Z^z:\ell\in C^\perp,\ z\in C\}.
\end{align}
Its generators are separate $X$ and $Z$ strings.
The representatives in \cref{eq:css} multiply by addition of their labels with no extra sign.

A stabilizer state on $k$ qubits is a common eigenstate of $k$ independent commuting Pauli labels.
Choose the signs of the generators so that the state has eigenvalue $+1$ for each.
Expanding the product of their outcome projectors expresses the rank-one projector as $2^{-k}$ times the sum of the signed group elements.
Every commuting list extends to a maximal commuting family by symplectic basis extension.
Each joint outcome projector is therefore a sum of orthogonal stabilizer projectors.

\subsection{Pseudo-states}\label{sec:pseudo}

\begin{definition}\label{def:pseudo}
A Hermitian operator $R$ is \emph{stabilizer-positive} if $\bra{b}R\ket{b}\ge 0$ for every stabilizer state $\ket{b}$.
A \emph{pseudo-state} is a stabilizer-positive operator of trace one.
\end{definition}

The $k$-qubit pseudo-states form exactly the polytope $\Lambda_k$~\cite{ZOR20}.
Heimendahl~\cite{Hei19} studied the corresponding polar description of the stabilizer polytope.
Stabilizer positivity allows negative eigenvalues even at trace one.
For example, $(I+X+Y+Z)/2$ has eigenvalues $(1\pm\sqrt{3})/2$.
It gives probability one to the positive outcome of each single-qubit Pauli measurement.
More generally, a pseudo-state gives a probability distribution on the joint outcomes of any commuting Pauli family.
Every Pauli expectation value therefore lies in $[-1,1]$.

We write $\|\cdot\|_\infty$ for the operator norm and $\|\cdot\|_1$ for the trace norm.
For a Hermitian operator $H=\sum_{P\in\calP_d}a_P P$, Pauli orthogonality gives $a_P=d^{-1}\Tr(PH)$.
Write $\ell_1(H)=\sum_P|a_P|$ for the coefficient norm.
An operator acts as the identity on unspecified registers.

\section{Non-interactive classical verification of BQP}\label{sec:protocol}

We construct a non-interactive classical argument for $\BQP$ in which the verifier prepares all its questions before learning the instance.
At setup, the verifier knows the decision circuit for inputs of length $n$.
For circuit evaluation (\cref{fig:protocol}), a universal circuit takes $x=\langle C,z,b\rangle$ as input and accepts if $C$ outputs $b$ on $z$.
Thus, the verifier can publish its key before $C$ and $z$ are chosen.

\begin{theorem}\label{thm:main}
Under \cref{ass:lwe}, every $\BQP$ promise problem $L$ has a non-interactive classical argument with private verification as in \cref{def:argument}.
Let $(\pk,\sk)\leftarrow\Setup(1^n,1^\lambda)$ and $l=n+\lambda$.
For each fixed $x\in L_{\mathrm{YES}}$ of length $n$, let $\pi\leftarrow\Prove(\pk,x)$.
Let $(x^*,\pi^*)$ be the output of a cheating prover $P^*$ given $\pk$.
There exists a negligible function $\xi$ such that
\begin{align}\label{eq:guarantee}
    \Pr[\Verify(\sk,x,\pi)=1] &\ge 1-e^{-2\lambda}, \nonumber\\
    \Pr[x^*\in L_{\mathrm{NO}},\ \Verify(\sk,x^*,\pi^*)=1]
        &\le e^{-2\lambda}+\xi(l).
\end{align}
The second bound holds for each nonuniform polynomial-size quantum prover family at all sufficiently large $l$.
The same prover may output a list of at most $q_{\mathrm{use}}$ pairs under one public key without receiving any verdicts.
For any polynomial list bound $q_{\mathrm{use}}$ in $l$, the probability that the verifier accepts any NO instance in the list is at most $q_{\mathrm{use}}(e^{-2\lambda}+\xi(l))$.
\end{theorem}

\subsection{The verification protocol}\label{sec:messages}

The verifier checks a computation by comparing the outcomes of hidden Pauli measurements with the target signs for the instance $x$.
The public key $\pk$ contains $J$ questions, each hiding a Pauli observable.
The prover answers all $J$ questions in a single classical proof $\pi$.
The verifier decodes the outcomes using $\sk$ and accepts if at least a fraction $\tau$ of the trials succeed.

A single measurement tests a randomly chosen term of the circuit-history score.
Write $S_x=\sum_{k=1}^{K_0}a_k(x)P_k$ for the score operator of \cref{sec:history}, where the $P_k$ are Pauli observables on $s$ qubits.
Each $P_k$ acts nontrivially on at most five qubits, all in the history or all in a single auxiliary register.
We index repeated occurrences of the same Pauli separately.
As in~\cite{MNS16,FHM18}, the magnitude $|a_k(x)|$ determines how often the verifier tests term $k$.
The target outcome for this term is $-\sgn(a_k(x))$.

The verifier can choose all the measurements at setup because only the coefficient signs depend on $x$.
It can therefore sample the terms using the score for $0^n$, even if $0^n$ lies outside the promise.
If the prover knew the index $k$, it could compute the target sign from $k$ and $x$ without performing any measurement.

To hide the sampled term, the verifier encodes its Pauli observable $P$ in a pair of matrices $Q=(A,U)$ as in \cref{sec:security}.
The prover receives $Q$ as a classical question.
The verifier keeps the decoding data $\omega$ private and uses them to recover a sign $D_P$ from the reply.
For the identity, it sets $D_I=1$.

At setup, the verifier generates $J$ independent questions together with their decoding data (\cref{alg:setup}).
Let $b_k(x)$ be the rounded value of $a_k(x)$ and $B_0$ a common upper bound on $\sum_k|b_k(x)|$, as specified below.
In trial $i$, the verifier draws $k_i=k$ with probability $|b_k(0^n)|/B_0$.
With the remaining probability, it sets $k_i=\bot$ and uses $P_\bot=I$.
It encodes each $P_{k_i}$ in a question $Q_i$.
The verifier publishes the questions with the common parameters $\mathsf{pp}$ and stores the pairs $(k_i,\omega_i)$ in $\sk$.

\begin{algorithm}[!t]
    \caption{$\Setup(1^n,1^\lambda)$}\label{alg:setup}
    \small
    \begin{algorithmic}[1]
        \State Compute the rounded score for $0^n$ and the public parameters $\mathsf{pp}$ by \cref{eq:round,eq:trial}.
        \For{$i=1,\ldots,J$} \Comment{Independent trials}
            \State Draw $k_i$ with $\Pr[k_i=k]=|b_k(0^n)|/B_0$ and assign the remaining mass to $\bot$.
            \State Generate $(Q_i,\omega_i)$ for $P_{k_i}$ by \Cref{prop:hidden}, taking $P_\bot=I$.
        \EndFor
        \State $\pk\gets(\mathsf{pp},(Q_i)_{i=1}^J)$,\quad $\sk\gets(\mathsf{pp},(k_i,\omega_i)_{i=1}^J)$
        \State \Return $(\pk,\sk)$ \Comment{Publish only $\pk$}
    \end{algorithmic}
\end{algorithm}

For each question, the honest prover prepares a fresh history state for $x$ and the auxiliary states prescribed by the circuit in \cref{sec:construction}.
It appends the fixed measurement ancillas of \cref{sec:security} to these $s$ qubits to obtain $\rho_x$ as in \cref{alg:prove}.
It sends the replies as one string $\pi\leftarrow\HiddenMeasure(\pk,\rho_x^{\otimes J})$.

\begin{algorithm}[!b]
    \caption{$\Prove(\pk,x)$}\label{alg:prove}
    \small
    \begin{algorithmic}[1]
        \State Prepare $J$ independent copies of the score state for $x$ as in \cref{sec:construction}.
        \State Append the measurement ancillas of \cref{sec:security} to each copy to obtain $\rho_x^{\otimes J}$.
        \State \Return $\HiddenMeasure(\pk,\rho_x^{\otimes J})$
    \end{algorithmic}
\end{algorithm}

The verifier uses $x$ to decide which decoded signs count as wins (\cref{alg:verify}).
For $k_i=k\ne\bot$, it records a win if $D_{P_k}=-\sgn(b_k(x))$.
For a dummy trial with $k_i=\bot$, a fair coin determines the win bit.
It accepts if at least $\lceil J\tau\rceil$ trials succeed.
The decoding data $\omega_i$ include a fresh random tape for trial $i$.
For a single proof, sampling these private coins at setup gives the same distribution as sampling them after receiving the proof.
The prover learns neither the coins nor the verifier's decision.

\begin{algorithm}[!t]
    \caption{$\Verify(\sk,x,\pi)$}\label{alg:verify}
    \small
    \begin{algorithmic}[1]
        \State \textbf{if} $|x|\ne n$ \textbf{then return} $0$
        \State Parse $\pi$ into $J$ replies, replacing each malformed reply by the all-zero reply.
        \For{$i=1,\ldots,J$}
            \State Read $(k,\omega_i)$ from $\sk$ at position $i$.
            \State \textbf{if} $k=\bot$ \textbf{then} set $W_i$ to the first bit of the tape in $\omega_i$ and \textbf{continue}
            \State Decode $D_{P_k}$ from reply $i$ using $\omega_i$.
            \State $W_i\gets\mathbf{1}\{D_{P_k}=-\sgn(b_k(x))\}$
        \EndFor
        \State \Return $\mathbf{1}\{\sum_{i=1}^J W_i\ge\lceil J\tau\rceil\}$
    \end{algorithmic}
\end{algorithm}

The verifier needs the bits of $x$ only to score trials that check the initial state.
The $\ndata$ data qubits start in $\ket{x0^{\ndata-n}}$, so we set $x_j=0$ for $j>n$.
Let $c_1$ be the first bit of the unary clock and write $\Pi_b=\ketbra{b}{b}$.
At time zero, the test penalizes an incorrect value on data qubit $j$ by
\begin{align}\label{eq:input-penalty}
    \Pi_0^{c_1}\Pi_{1-x_j}^j
    &=\tfrac14\bigl(I+Z_{c_1}-(-1)^{x_j}Z_j-(-1)^{x_j}Z_{c_1}Z_j\bigr).
\end{align}
Changing $x_j$ reverses the signs of the last two terms while all four magnitudes remain $1/4$.
The remaining tests depend only on the fixed circuit.

Rounding the coefficients to dyadics with a common denominator allows exact sampling with polynomially many random bits.
Let $B\ge\sum_k|a_k(x)|$ and $G>0$ be the coefficient bound and energy gap of the circuit-history test (\cref{prop:history}).
Write $\lceil b\rceil_2$ for the smallest power of two at least $b>0$ and set $B_0=\lceil\max(1,B)\rceil_2$.
The rounded coefficients satisfy
\begin{align}\label{eq:round}
    \sum_k |b_k(x)|&\le B_0,\qquad \sum_k |b_k(x)-a_k(x)|\le G/16.
\end{align}
The coefficients in \cref{eq:input-penalty} are already dyadic and remain exact.
For each other coefficient, the verifier finds a dyadic interval of width at most $G/(16K_0)$ containing it and takes the point closest to zero.

The threshold $\tau$ corresponds to the midpoint between the YES and NO energy bounds $G$ and $2G$.
In terms of the normalized gap $\gamma$, the protocol parameters are
\begin{align}\label{eq:trial}
    \gamma&=G/B_0,\qquad J=\lceil64\lambda/\gamma^2\rceil,\qquad \tau=\tfrac12-3\gamma/4.
\end{align}
The verifier uses $s$, $\gamma$ and $J$ to set the common parameters $\mathsf{pp}$ of the hidden measurement protocol (\cref{sec:security}).
The score includes the input register, so $s\ge n$ as required by \Cref{prop:hidden}.

\Needspace{9\baselineskip}
\subsection{Analysis of a single trial}\label{sec:ingredients}

A single trial converts the energy gap of the circuit-history test into a gap in win probability.
Consider first an ideal verifier that measures the sampled Pauli directly on a state $\rho$.
For a term $k$, the probability of the target outcome is $\tfrac12(1-\sgn(b_k(x))\Tr(P_k\rho))$.
Since $|b_k(0^n)|=|b_k(x)|$, the win probability averaged over all terms and the dummy trial is $\tfrac12-\sum_k b_k(x)\Tr(P_k\rho)/(2B_0)$.
Before rounding, this is $\tfrac12-\Tr(S_x\rho)/(2B_0)$.
Thus, scores $G$ and $2G$ give win probabilities $\tau+\gamma/4$ and $\tau-\gamma/4$, respectively.

To apply this calculation to an arbitrary efficient prover, we need an energy gap that holds for pseudo-states.
Indeed, the hidden measurement protocol relates the expected decoded signs to the Pauli expectations of a common pseudo-state.
We prove the required energy gap in \cref{sec:history}.

\begin{proposition}[Circuit-history test]\label{prop:history}
Given the decision circuit for inputs of length $n$, a classical polynomial-time algorithm specifies a family of $s$-qubit scores $S_x=\sum_{k=1}^{K_0}a_k(x)P_k$.
Each $P_k$ acts nontrivially on at most five qubits.
Only the signs of the real coefficients $a_k(x)$ can depend on $x$.
The algorithm specifies all Pauli labels $P_k$ and computes the coefficients to any polynomial number of bits.
It gives a common bound $B\ge\sum_k|a_k(x)|$ and a gap $0<G\le1/4$.
The number of terms $K_0$ and the quantities $s,B,1/G$ are polynomially bounded in the circuit size.
On a YES instance $x$, an efficient quantum circuit prepares a state of score at most $G$.
On a NO instance $x$, every pseudo-state has score at least $2G$.
\end{proposition}

A prover that answers all questions jointly can correlate the outcome of a trial with whether that trial is decisive.
A trial is decisive when the other trials fall one win short of the threshold.
For a fixed statement $x$, we use a bit $F$, called the \emph{flag}, to record whether the prover chooses $x$ and the trial is decisive.

The hidden measurement protocol controls the mean of $F D_P$ for any flag computed efficiently with the reply.
In the single-trial experiment, a fixed algorithm receives the public question and returns both the reply and $F$.
Its auxiliary input must be independent of the trial and have the same law for every $P$.
It has no other access to the verifier's private randomness.
For each Pauli $P$, write
\begin{align}\label{eq:decoded-moments}
    m_P^{\mathrm{fin}}&=\bbE[F D_P\mid P],
    &p&=\Pr[F=1\mid P=I].
\end{align}
Here, each $P$ specifies a separate experiment, including Paulis absent from the score.
The superscript denotes the finite-precision implementation.

\begin{proposition}[Hidden Pauli measurements]\label{prop:hidden}
Suppose that \Cref{ass:lwe} holds.
Fix $s\ge n$ score qubits, a rational precision $0<\gamma\le1/4$ and a trial count $J\ge1$.
Assume that these parameters are efficiently specified and that $s,1/\gamma,J$ are polynomially bounded in $l=n+\lambda$.
There is a hidden Pauli measurement protocol with an efficient classical verifier and an efficient quantum prover.

For any $s$-qubit state $\rho$ prepared independently of the verifier's randomness, the sign decoded from the honest reply satisfies
\begin{align}\label{eq:measure-honest}
    \bigl|\bbE[D_P\mid P]-\Tr(P\rho)\bigr|&\le\gamma/16.
\end{align}

Fix a nonuniform polynomial-size quantum algorithm that jointly produces a reply and a flag in the single-trial experiment.
We allow classical advice and count the preparation of any auxiliary quantum state in the circuit size.
For all sufficiently large $l$, there is a single pseudo-state $\widetilde{R}$ on the score qubits such that for every Pauli $P$,
\begin{align}\label{eq:measure-flag}
    \bigl|\Pr[F=1\mid P]-p\bigr|&\le\zeta,
    &\bigl|m_P^{\mathrm{fin}}-p\Tr(P\widetilde{R})\bigr|&\le\epsilon_{\mathrm{mom}}.
\end{align}
The errors $\zeta$ and $\epsilon_{\mathrm{mom}}$ are independent of the algorithm and satisfy $2^n J(\zeta+\epsilon_{\mathrm{mom}})\le\poly(l)2^{-2l}$.
\end{proposition}

The weighted estimate in \cref{eq:measure-flag} applies even when the prover rarely chooses $x$ because it involves no division by $\Pr[F=1]$.
Taking $F=1$ recovers \cref{eq:overview-moments}.
We prove \Cref{prop:hidden} in \cref{sec:hidden}.

On a YES instance, the honest prover wins a trial with probability at least $c=\tau+\gamma/8$.
For a fixed statement $x$ of length $n$, let $W$ denote the win bit of a designated trial evaluated for $x$.
The honest state has score at most $G$ by \Cref{prop:history}.
Rounding changes the score by at most $G/16$, and \cref{eq:measure-honest} bounds the error in each sign mean by $\gamma/16$.
Since the dummy trial contributes a fair bit, we obtain
\begin{align}\label{eq:yes}
    \Pr[W=1]&\ge \frac12-\frac{G+G/16}{2B_0}-\frac{\gamma}{32} \ge c,\qquad c=\frac12-\frac{5\gamma}{8}.
\end{align}

On a NO instance, we bound the joint probability that the prover wins the trial and $F=1$.
For an independent coin of mean $a=\tau-\gamma/8$, this probability would be $a\,\bbE F$.

\begin{lemma}[A weighted win bound]\label{lem:weighted}
Fix a NO instance $x$ and an efficient algorithm that computes the designated reply and a flag $F$ as in \Cref{prop:hidden}.
Under \Cref{ass:lwe}, for all sufficiently large $l$ the win bit satisfies
\begin{align}\label{eq:side}
    \bbE[FW]&\le a\,\bbE F+\epsilon_*,\qquad
    a=\tfrac12-\tfrac{7\gamma}{8},\qquad
    \epsilon_*=\zeta+\epsilon_{\mathrm{mom}}.
\end{align}
\end{lemma}

\begin{proof}
By \Cref{prop:hidden}, a single pseudo-state $\widetilde{R}$ accounts for all the weighted means up to error $\epsilon_{\mathrm{mom}}$.
Its score is at least $2G$ by \Cref{prop:history}.
Each Pauli expectation lies in $[-1,1]$, so the rounded score is at least $2G-G/16=31G/16$ by \cref{eq:round}.
Since the rounded coefficients have total absolute value at most $B_0$, \cref{eq:measure-flag} gives
\begin{align}\label{eq:no}
    \sum_k b_k(x)m_{P_k}^{\mathrm{fin}}
    &\ge p\sum_k b_k(x)\Tr(P_k\widetilde{R})-B_0\epsilon_{\mathrm{mom}}
    \ge \frac{31G}{16}p-B_0\epsilon_{\mathrm{mom}}.
\end{align}

The sampling rule converts this score bound into an upper bound on $\bbE[FW]$.
For occurrence $k$, the win indicator is $(1-\sgn(b_k(x))D_{P_k})/2$.
The dummy bit is independent of the flag.
Averaging over the occurrence index and the dummy trial gives
\begin{align}\label{eq:win}
    \bbE[FW]&=\tfrac12\bbE F-\frac{1}{2B_0}\sum_k b_k(x)m_{P_k}^{\mathrm{fin}} \nonumber\\
    &\le\tfrac12\bbE F-\frac{31\gamma}{32}p+\tfrac12\epsilon_{\mathrm{mom}}.
\end{align}
The flag bound in \cref{eq:measure-flag} gives $p\ge\bbE F-\zeta$ after averaging over the same trials.
Substituting this inequality and using $31/32>7/8$ and $\gamma\le1/4$ proves \cref{eq:side}.
\end{proof}

\subsection{Completeness and adaptive soundness}\label{sec:threshold}

The threshold test amplifies the single-trial gap even when the prover chooses the instance and all its replies jointly.
For the honest prover, independence gives concentration directly.
For a cheating prover, we compare the number of wins with a sum of independent Bernoulli variables.
We replace one variable at a time by the corresponding win bit and use \cref{lem:weighted} to bound the increase in acceptance probability.
A similar use of a decisive coordinate appears in hardness amplification for weakly verifiable puzzles~\cite{HS11}.
Related results on post-quantum threshold repetition cover public-coin and three-message arguments~\cite{HK25} and private-coin arguments transformed using homomorphic encryption~\cite{BHKS26}.

\begin{proof}[Proof of \cref{thm:main}]
Completeness follows from the independence of the honest trials.
Since $c-\tau=\gamma/8$, Hoeffding's inequality~\cite{Hoe63} bounds the rejection probability by $\exp[-2J(\gamma/8)^2]\le e^{-2\lambda}$.

For adaptive soundness, we bound the joint probability that the prover chooses a given NO instance $x$ and the verifier accepts.
The leading term will be proportional to $\Pr[x^*=x]$.
Given the prover's output $(x^*,\pi^*)$, write $W_j(x)$ for the win bit of trial $j$ evaluated on $\pi^*$ with the target signs for $x$.
Independently of the execution, draw $J$ independent Bernoulli bits $Z_1,\ldots,Z_J$ of mean $a$.
Let $p_i(x)$ be the probability that $x^*=x$ and $W_1(x),\ldots,W_i(x),Z_{i+1},\ldots,Z_J$ reach the threshold.
Our target is $p_J(x)$.

Replacing $Z_i$ by $W_i(x)$ can increase this probability only if $x^*=x$ and the other bits fall one win short.
We use this event as the flag in \cref{lem:weighted}, giving
\begin{align}\label{eq:hybrid}
    F_{i,x}&=\mathbf{1}_{\{x^*=x\}}\,
    \mathbf{1}\left\{\sum_{j<i}W_j(x)+\sum_{j>i}Z_j=\lceil J\tau\rceil-1\right\}, \nonumber\\
    p_i(x)-p_{i-1}(x)&=\bbE[F_{i,x}(W_i(x)-a)]\le\epsilon_* .
\end{align}
The equality uses independence of $Z_i$ from the flag.

A single efficient algorithm can compute both the reply and the flag in \cref{eq:hybrid} without the private data of trial $i$.
It generates the other trials, inserts the given question at position $i$ and runs the joint prover once.
It computes the flag from the earlier private decodings, the later independent bits and the equality test $x^*=x$.
This test is efficient even when membership in $L_{\mathrm{NO}}$ is hard to decide.
We may fix the independent bits as classical advice and then average over them.

Nonuniformity makes the bound simultaneous over all $x$, indices $i$ and choices of the independent bits.
For each prover family, a single polynomial bounds the size of the circuits with these values hardwired.
Choosing a violating circuit at each of infinitely many lengths would therefore contradict \Cref{prop:hidden}.

Only the additive error accumulates over all $2^n$ statements.
Since $\tau-a=\gamma/8$, Hoeffding's inequality and independence give $p_0(x)\le e^{-2\lambda}\Pr[x^*=x]$.
Telescoping \cref{eq:hybrid} yields $p_J(x)\le p_0(x)+J\epsilon_*$.
The events $x^*=x$ are disjoint, so summing over NO instances of length $n$ gives
\begin{align}\label{eq:threshold}
    \Pr[x^*\in L_{\mathrm{NO}},\ \Verify(\sk,x^*,\pi^*)=1]
    &\le e^{-2\lambda}\Pr[x^*\in L_{\mathrm{NO}}]+2^{n}J\epsilon_* .
\end{align}
Since $2^nJ\epsilon_*\le\poly(l)2^{-2l}$, \cref{eq:threshold} proves the soundness bound in \cref{eq:guarantee}.

A union bound extends soundness to a list of at most $q_{\mathrm{use}}$ claims.
Since the prover receives no verdicts, the entire list can be generated from $\pk$.
For each fixed position, return the pair at that position or a statement of invalid length if the position is absent.
Nonuniformity gives the same bound at every position, regardless of correlations between proofs.

Both parties run in polynomial time by \Cref{prop:history,prop:hidden}, since $s,1/\gamma$ and $J$ are polynomially bounded in $l$.
The sum over statements in \cref{eq:threshold} occurs only in the proof.
\end{proof}

Applying \cref{thm:main} to circuit evaluation gives the protocol in \cref{fig:protocol}.
On $x=\langle C,z,b\rangle$, a uniform $\BQP$ evaluator runs $C$ on $z$ and accepts if the output is $b$, with the usual $2/3$ versus $1/3$ promise.
Padding descriptions to length $n$ lets the prover choose the circuit after setup.

The honest prover estimates the output bit $b$ by majority vote and proves the resulting claim with fresh randomness.
It sends $(b,\pi)$ with $\pi\leftarrow\Prove(\pk,\langle C,z,b\rangle)$.
The verifier checks the proof for the requested circuit and input, reporting $b$ on acceptance and rejecting otherwise.

On a promised computation, the majority vote and the honest proof each contribute at most $e^{-2\lambda}$ to the failure probability.
Thus, the honest execution reports the correct bit with probability at least $1-2e^{-2\lambda}$.
An incorrect report requires acceptance of a NO instance, so its probability is at most $e^{-2\lambda}+\xi(l)$ by \cref{eq:guarantee}.

\section{Hidden Pauli measurements}\label{sec:hidden}

We construct a protocol for delegating a Pauli measurement without revealing the observable $P$ to the prover (\cref{prop:hidden}).
The verifier decodes a sign $D_P$ whose mean on an honest reply approximates $\Tr(P\rho)$ for the prover's state $\rho$.

Even for a prover that never measures a state, the decoded means must admit a common interpretation.
For each efficient algorithm producing a reply and a flag $F$, we obtain one pseudo-state $\widetilde{R}$ such that $\bbE[F D_P\mid P]$ is close to $p\Tr(P\widetilde{R})$ for every $P$.
Here, $p$ is the flag probability for $P=I$.

\subsection{The measurement protocol}\label{sec:security}

The verifier recovers the $Z$ and $X$ contributions to a Pauli measurement from two parts of one classical reply.
The prover encodes each qubit in the low bit of an integer register, so a unit translation flips that bit.
The computational basis outcome encodes a parity of the low bits and the Fourier outcomes encode a translation phase.
To recover both, we arrange for the translation to preserve the parity.

A mask of $Y$ operators makes the $X$ and $Z$ strings commute for any $P=P(a,b)$.
The prover appends $r=2s+1$ copies of $\ket{+i}=(\ket{0}+i\ket{1})/\sqrt{2}$ to the $s$ score qubits, giving $N=3s+1$ qubits.
Since $Y\ket{+i}=\ket{+i}$, the mask preserves the expectation of $P$.

The verifier chooses the mask parity to cancel the commutation sign of $X^a$ and $Z^b$.
For $P\ne I$, it samples $y_{\mathrm{ref}}\in\bbF_2^r$ uniformly among strings of parity $k(a,b)$ other than $k(a,b)\mathbf{1}$, where $\mathbf{1}$ is the all-ones vector.
For $P=I$, it sets $y_{\mathrm{ref}}=0$.
With $|y_{\mathrm{ref}}|$ denoting Hamming weight, the lift is
\begin{align}\label{eq:mask}
    \ell&=(a,y_{\mathrm{ref}}),& z&=(b,y_{\mathrm{ref}}), \nonumber\\
    \widetilde{P}&=P(a,b)\otimes Y^{y_{\mathrm{ref}}}=\sigma X^\ell Z^z,& \sigma&=i^{\sum_j a_jb_j+|y_{\mathrm{ref}}|}\in\{-1,1\}.
\end{align}
The parity condition gives $\ell^\top z=0$ over $\bbF_2$, so $X^\ell$ and $Z^z$ commute.
The exclusion allows the coupling in \cref{lem:embedding}.

The verifier encodes both strings in a linear map $(x_0,r_0)\mapsto Ax_0+Ur_0$ over $\bbZ_q$.
Here, $A\in\bbZ_q^{m\times\kappa}$, $U\in\bbZ_q^{m\times N}$ and $q=2^h$ is the modulus in \cref{ass:lwe}.
The verifier lifts $\ell$ to $v$ by replacing each one independently by a uniform sign and leaving zeros unchanged.
For decoding, it needs a private vector $t\in\{-1,0,1\}^m$ and matrix $K\in\bbZ_q^{\kappa\times N}$ satisfying the following relations modulo $q$ with noise $E\in\bbZ^{m\times N}$.
\begin{align}\label{eq:decoder-identities}
    t^\top A&=0,\qquad t^\top U=(q/2)z^\top+t^\top E,\qquad Uv-AKv=Ev.
\end{align}
Applying $t^\top$ isolates the parity $z^\top r_0\bmod 2$ up to noise.
Translating $(x_0,r_0)$ by $(-Kv,v)$ flips the low bits selected by $\ell$ and changes the image by only $Ev$.

To encode the parity, the verifier uses one binary column $g\in\bbF_2^m$.
For $z\ne0$, it draws $t$ from the product law with probabilities $(1/4,1/2,1/4)$ on $(-1,0,1)$, conditioned on $t\ne0$.
It draws $A,g$ uniformly subject to $t^\top A=0\bmod q$ and $t^\top g=1\bmod 2$.
The first nonzero entry of $t$ is a unit in both rings, so the verifier samples all other rows independently and solves for this row.
For $z=0$, it sets both $t$ and $g$ to zero and draws $A$ uniformly.

The verifier hides the binary encoding by adding $AK$ and the noise $E$.
Independently of $A,g,t,v$, it draws a uniform $K$ and independent entries of $E$ with target Gaussian width $u$.
It sets
\begin{align}\label{eq:single-key}
    U&=AK+(q/2)g z^\top+E\bmod q.
\end{align}
The choice of $t$ gives the parity identities in \cref{eq:decoder-identities}, and the translation identity follows since $z^\top v$ is even.
In trial $i$ of \cref{alg:setup}, the verifier publishes $Q_i=(A,U)$ and stores $\sigma,t,v,K$ and a fresh random tape in $\omega_i$.
Dummy questions have the same dimensions.

The prover answers each question with a computational basis outcome $y$ and two Fourier outcomes $d_x,d_r$ (\cref{alg:hidden-measure}).
To encode the low bits, it applies the isometry
\begin{align}\label{eq:comb}
    |b_0\rangle&\longmapsto R_c^{-N/2} \sum_{w_0\in[R_c]^N}|r_0=b_0+2w_0\rangle.
\end{align}
Here, $b_0$ is an $N$-bit string and $[R]=\{0,\ldots,R-1\}$ for a positive integer $R$.
In each $h$-bit coordinate, the next $\log_2 R_c$ bits after the low bit are in uniform superposition and the high bits are zero.

The prover measures a noisy value of $Ax_0+Ur_0$ before measuring the two input registers in the Fourier basis.
It prepares uniform superpositions over $x_0\in\bbZ_q^\kappa$ and $e_0\in[R_e]^m$.
It adds $Ax_0+Ur_0$ to the last register modulo $q$ and measures $y=Ax_0+Ur_0+e_0\bmod q$.
The Fourier transform on each coordinate of $x_0,r_0$ has entries $q^{-1/2}\exp(2\pi i jk/q)$.
The prover processes the $J$ copies of $\rho_x$ independently and returns $\pi=((y_i,d_{x,i},d_{r,i}))_{i=1}^J$.

\begin{algorithm}[!b]
    \caption{$\HiddenMeasure(\pk,\rho_x^{\otimes J})$}\label{alg:hidden-measure}
    \small
    \begin{algorithmic}[1]
        \For{$i=1,\ldots,J$}
            \State Encode copy $i$ in register $r_0$ by \cref{eq:comb}.
            \State Prepare uniform superpositions over $x_0\in\bbZ_q^\kappa$ and $e_0\in[R_e]^m$.
            \State $e_0\gets A_i x_0+U_i r_0+e_0\bmod q$ \Comment{Coherent addition}
            \State Measure $e_0$ in the computational basis to obtain $y_i$.
            \State Measure $x_0$ and $r_0$ in the Fourier basis to obtain $d_{x,i}$ and $d_{r,i}$.
        \EndFor
        \State \Return $((y_i,d_{x,i},d_{r,i}))_{i=1}^J$
    \end{algorithmic}
\end{algorithm}

The verifier combines the translation phase from $(d_x,d_r)$ and the parity from $y$ into one sign $D_P$.
For a genuine trial, the target mean over the independent decoding coin is
\begin{align}\label{eq:sign}
    &\sigma \cos\left(\frac{2\pi}{q}(v^\top d_r-d_x^\top Kv)\right) \cos\left(\frac{2\pi}{q}t^\top y\right).
\end{align}
For the product $\mu$ of the cosines, the verifier draws a sign with probability $(1+\mu)/2$ of $+1$ and multiplies it by $\sigma$ exactly.
It sets $D_I=1$ exactly.
The coefficient sign enters only in \cref{alg:verify}.

We choose $R_c,R_e$ to limit the overlap loss under translation and $q$ to dominate the noise in $t^\top y$.
For dimension $\kappa$, the row count $m$, noise width $u$ and entry bound $B_E$ satisfy
\begin{align}\label{eq:gauss-params}
    m&=2(\kappa h+N+\kappa+1),& a_*&=mN,& u^2&=2a_*\kappa^2, \nonumber\\
    B_E&=\lceil u\kappa\rceil,& R_c&=\lceil N\kappa\rceil_2,& R_e&=\lceil mNB_E\kappa\rceil_2.
\end{align}

After fixing $s,\gamma,J$, the verifier doubles $\kappa$ from $2$ until
\begin{align}\label{eq:gauss-choice}
    \kappa&\ge \max(N,128/\gamma),& q&\ge32m R_e\kappa, \nonumber\\
    \kappa^\beta&\ge 2\bigl(s+l+\lceil\log_2(J/\gamma)\rceil+20\bigr),& a_*2^{-\kappa^2}&\le 1/12.
\end{align}
The last line offsets the two exponential losses in \cref{eq:security} and controls the Gaussian sampling error.
All tests reduce to integer comparisons since $J/\gamma$ is rational and we can raise the third inequality to the denominator of the fixed rational $\beta$.
For $N\le\kappa$, we have $m=O(\kappa\log\kappa)$ and $B_E=O(\kappa^3\sqrt{\log\kappa})$.
It follows that $mR_e\kappa=O(\kappa^8(\log\kappa)^{5/2})$, whereas $q=\kappa^{16}$ for the dimensions considered.
The selected $\kappa$ is polynomial in $l$ and satisfies $\kappa\ge l$.

The verifier bounds the running time of both conditional samplers.
For $P\ne I$, it chooses $r-1$ uniform mask bits and sets the last bit to enforce the parity.
After $\kappa$ consecutive excluded strings, it uses a fixed allowed string, changing any sign mean by at most $\epsilon_{\mathrm{mask}}=2^{1-(r-1)\kappa}$.
For $z\ne0$, it draws $t$ once without conditioning and replaces the zero vector by the first unit vector.
This costs at most $2^{-m}$ in total variation.

The verifier implements the decoding coin with $O(\kappa+h)$ bits of fixed-point precision.
It reduces phase numerators modulo $q$ and evaluates the cosines exactly at $0$ and $\pi$.
The dyadic coin costs at most $2^{-\kappa}$ in a sign mean, giving total error $\epsilon_V=2^{1-m}+2^{-\kappa}$ including the change in $t$.

The prover implements the Fourier transforms with $O((N+\kappa)h^2)$ controlled rotations.
As in \cref{sec:construction}, we measure operator norm error up to one global phase for each gate including its controls.
An error of at most $2^{-\kappa}$ divided by twice the gate count gives total error at most $\epsilon_Q=2^{-\kappa}$ in any sign mean by telescoping~\cite{DN06}.

The Gaussian sampler of \cref{app:sampler} truncates each entry at $\kappa u$, so $\|E\|_{\max}\le B_E$ for every key.
Here, $\|\cdot\|_{\max}$ denotes the largest absolute entry.
The total variation error for the whole matrix is at most $\epsilon_{\mathrm{sam}}=2^{-\kappa}+16a_*g_0$, where $g_0=\exp(-\pi\kappa^2/2)$.
We use this bound when comparing contexts.
All three algorithms run in polynomial time.
The public matrices occupy $Jm(\kappa+N)h$ bits and the proof occupies $J(m+\kappa+N)h$ bits.

For any fixed mask and matrices, the product of the cosines in \cref{eq:sign} estimates the expectation of $X^\ell Z^z$ on the honest state.

\begin{lemma}[Honest decoding]\label{lem:honest}
For every $s$-qubit state $\rho$ independent of the question generation, the honest reply on $\rho$ with the prescribed mask qubits satisfies $|\bbE[D_P\mid P]-\Tr(P\rho)|\le\gamma/16$.
\end{lemma}

\begin{proof}
The second cosine in \cref{eq:sign} approximates the $Z^z$ parity on every occupied branch of the answer circuit.
Fix the mask and the randomness used to generate the matrices, with $\|E\|_{\max}\le B_E$.
We average over the honest measurements and the independent decoding coin.
Since $r_0=b_0+2w_0$, the parity identities in \cref{eq:decoder-identities} give
\begin{align}\label{eq:branch}
    t^\top y&=(q/2)z^\top b_0+t^\top(Er_0+e_0)\pmod q.
\end{align}
The last term has an integer representative of magnitude at most $m(2NR_cB_E+R_e)$.
Thus, the second cosine differs from $(-1)^{z^\top b_0}$ by at most $2\pi m(2NR_cB_E+R_e)/q$ pointwise.

The first cosine represents the Hermitian part of a translation that leaves the measured register $y$ fixed.
In our Fourier convention, the translation $(x_0,r_0,y)\mapsto(x_0-Kv,r_0+v,y)$ has eigenvalue $\exp(2\pi i(v^\top d_r-d_x^\top Kv)/q)$.
Since the second cosine acts only on $y$, it commutes with the translation.
We can evaluate their product before measuring $y$ and take the real part.
By unitarity, replacing the second cosine by the parity sign before translation costs at most the pointwise error.

The translation flips the low bits selected by $\ell$ and loses overlap only at the endpoints of the uniform superpositions.
By \cref{eq:decoder-identities}, keeping $y$ fixed translates the error register by $-Ev$.
For a low-bit string $b$, the fraction of words that overlap the target superposition is
\begin{align}\label{eq:overlap}
    c_v(b)&= \prod_{j:\ell_j=1}\left(1-\frac{\mathbf{1}_{\{v_j=2b_j-1\}}}{R_c}\right) \prod_{i=1}^m\left(1-\frac{|(Ev)_i|}{R_e}\right).
\end{align}
Each shifted low bit can lose one endpoint of its interval.
Coordinate $i$ of the error register loses exactly $|(Ev)_i|$ endpoints.
The modulus bounds exclude wraparound into the intervals.
The uniform register $x_0$ is invariant under translation.

The overlap factors quantify the error in the expectation of $X^\ell Z^z$.
For a pure physical state $\sum_b\psi_b\ket{b}$, replacing the second cosine by the parity gives the translated matrix element $\sum_b\overline{\psi_{b+\ell}}\psi_b(-1)^{z^\top b}c_v(b)$.
Setting $c_v(b)=1$ gives the expectation of $X^\ell Z^z$.
The cost is at most $N/R_c+mNB_E/R_e$ by Cauchy--Schwarz.
Linearity extends the estimate to mixed states.
Restoring $\sigma$ gives the desired expectation for every mask, so the finite mask sampler incurs no additional honest error.

Including implementation errors, the absolute error $\epsilon_{\mathrm{hon}}$ satisfies
\begin{align}\label{eq:honest}
    \epsilon_{\mathrm{hon}}&\le \frac{N}{R_c}+\frac{mNB_E}{R_e} +\frac{2\pi m(2NR_c B_E+R_e)}q +\epsilon_V+\epsilon_Q.
\end{align}
The parameter choices give $2NR_c B_E\le4R_e$ since $m\ge N$ and the next power of two is less than twice its argument.
The first three terms total at most $3/\kappa$ by \cref{eq:gauss-params,eq:gauss-choice}.
The others total at most $1/\kappa$ since $\kappa\ge128/\gamma\ge512$.
This gives the claim by \cref{eq:gauss-choice}.
\end{proof}

\subsection{Consistency in CSS contexts}\label{sec:consistency}

Within each CSS context $\calC(C)$, the weighted means of any prover agree up to statistical error with the moments of a nonnegative measure on joint outcomes.
For efficient provers, \cref{ass:lwe} also gives approximate agreement across contexts on every shared observable.

To compare contexts, we encode $X^\ell Z^z$ in any $\calC(C)$ containing it.
By \cref{eq:css}, $z\in C$ and $\ell\in C^\perp$.
Let the rows of $W\in\bbF_2^{d_C\times N}$ form a basis of $C$, where $d_C=\dim C$, and write $z=W^\top\eta_z$ for the unique $\eta_z\in\bbF_2^{d_C}$.

The verifier encodes the basis parities together and uses $t$ to select the requested combination $\eta_z$.
It samples $v$ and $t$ as in \cref{sec:security} and replaces the column $g$ by a matrix $G_{\mathrm{bin}}\in\bbF_2^{m\times d_C}$.
For $z=0$, it draws $A$ and $G_{\mathrm{bin}}$ independently and uniformly.
Otherwise, it draws them uniformly subject to
\begin{align}\label{eq:constraints}
    t^\top A&=0\bmod q,\qquad t^\top G_{\mathrm{bin}}=\eta_z^\top\bmod 2.
\end{align}
The same pivot rule applies.
With $K,E$ sampled as in \cref{sec:security}, the question is
\begin{align}\label{eq:key}
    (A,U),\qquad U&=AK+(q/2)(G_{\mathrm{bin}}W)+E\bmod q.
\end{align}
The map $b\mapsto(q/2)b$ embeds the binary product additively in $\bbZ_q$.
The relations in \cref{eq:decoder-identities} hold since $t^\top G_{\mathrm{bin}}W=z^\top$ over $\bbF_2$ and $W\ell=0$.
For $C=\Span\{z\}$, the product $G_{\mathrm{bin}}W$ reduces to $gz^\top$ for $z\ne0$ and vanishes for $z=0$, recovering \cref{eq:single-key}.

We compare contexts for a fixed algorithm returning $(y,d_x,d_r)$ and a flag $F$ as in \Cref{prop:hidden}.
For $X^\ell Z^z\in\calC(C)$, write $\widehat{\mu}_C(\ell,z)$ for the mean of $F$ times the decoded sign before multiplication by $\sigma$.
For each polynomial-size family, the computational bounds hold uniformly over contexts and observables for all sufficiently large $l$, with starting length depending on the family.

\begin{lemma}[Joint CSS outcomes]\label{lem:joint}
For every $C$ and every algorithm computing the reply and flag, there is a nonnegative measure $\calD_C$ of mass at most one on joint outcomes of $\calC(C)$.
Its unnormalized sign moments $\mu_C(\ell,z)$ satisfy
\begin{align}\label{eq:joint}
    |\widehat{\mu}_C(\ell,z)-\mu_C(\ell,z)| &\le\epsilon_{\mathrm{stat}}=q^\kappa 2^{N-m}+\epsilon_V.
\end{align}
The mass $\mu_C(0,0)$ also approximates the probability of the flag on each question in the context.
More precisely,
\begin{align}\label{eq:flag-law}
    |\Pr[F=1\mid C,\ell,z]-\mu_C(0,0)|&\le 2\epsilon_{\mathrm{stat}}.
\end{align}
\end{lemma}

\begin{proof}
We construct $\calD_C$ from a single experiment independent of the choice of observable.
Draw $A,G_{\mathrm{bin}}$ independently and uniformly, omitting \cref{eq:constraints}.
Sample $K,E$ as in the protocol and obtain a reply and flag for \cref{eq:key}.
Condition on $A,G_{\mathrm{bin}},K,E$, the reply and the flag.

We assign signs to the $X$ strings using the Fourier outcomes.
Put $\theta=2\pi(d_r-K^\top d_x)/q$.
Choose independent signs $(-1)^{a_j}$ of means $\cos\theta_j$.
The lift $v$ is independent of these variables.
Averaging its independent signs gives
\begin{align}\label{eq:lift-phase}
    \bbE_v\cos(v^\top\theta) &=\prod_{j:\ell_j=1}\cos\theta_j.
\end{align}
This is the conditional mean of $(-1)^{\ell^\top a}$ for every $\ell$.
It accounts for the entire decoder when $z=0$.

For the $Z$ strings, we use $y$ to define a distribution $p_y$ on $\bbF_2^{d_C}$.
Set
\begin{align}\label{eq:kernel}
    \Phi(b)&=\prod_{i=1}^m \cos^2(\pi b_i/q), \nonumber\\
    M_c(y)&=\sum_{x_0\in\bbZ_q^\kappa} \Phi\bigl(y-Ax_0-(q/2)G_{\mathrm{bin}}c\bigr),\qquad M(y)=\sum_c M_c(y), \nonumber\\
    p_y(c)&=\frac{M_c(y)}{M(0)} +2^{-d_C}\left(1-\frac{M(y)}{M(0)}\right).
\end{align}
We will verify that $M(0)\ge1$ and $0\le M(y)\le M(0)$.
Draw $c$ from $p_y$ independently of $a$ given the conditioned data.
Assign $X^\ell Z^z$ the sign $(-1)^{\ell^\top a+\eta_z^\top c}$.
These signs respect multiplication because $z\mapsto\eta_z$ is linear.
Weighting by $F$ and averaging over the unconstrained experiment defines $\calD_C$.
This measure need not be efficiently samplable.

The Fourier expansion of $\Phi$ recovers the row constraints in \cref{eq:constraints} and explains the normalization by $M(0)$.
Put $D_0=q^\kappa 2^{d_C}$ and let $T_0$ be a vector with the unconditioned ternary law of $t$.
Each coordinate has characteristic function $(1+\cos(2\pi b_i/q))/2$.
The joint characteristic function is therefore $\Phi(b)$.
For $\eta\in\bbF_2^{d_C}$, write $S_\eta(y)=\sum_c(-1)^{\eta^\top c}M_c(y)$.
Expanding $\Phi$ in \cref{eq:kernel} gives
\begin{align}\label{eq:characters}
    S_\eta(y)&=D_0\,\bbE_{T_0}\left[
    \mathbf{1}_{\{T_0^\top A=0,\ T_0^\top G_{\mathrm{bin}}=\eta^\top\}}
    \cos(2\pi T_0^\top y/q)\right].
\end{align}
The two constraints follow from character orthogonality.
For the first, average $\exp(-2\pi i T_0^\top Ax_0/q)$ over uniform $x_0$.
For the second, average $(-1)^{T_0^\top G_{\mathrm{bin}}c+\eta^\top c}$ over uniform $c$.
Averaging over $T_0$ and taking the real part gives \cref{eq:characters}.

The trivial character shows that $p_y$ is a probability distribution.
At $\eta=0$, the left side of \cref{eq:characters} is $M(y)$, so the bound $\cos(2\pi T_0^\top y/q)\le1$ gives $M(y)\le M(0)$.
The kernel is nonnegative and the term $x_0=0,c=0$ contributes one to $M(0)$.

The average normalizing factor is close to one because only $T_0=0$ makes the row constraints degenerate.
For each fixed nonzero $T_0$, the two constraints have probability $1/D_0$ under uniform matrices.
The zero vector occurs with probability $p_0=2^{-m}$.
Averaging \cref{eq:characters} at $y=0$ gives
\begin{align}\label{eq:mass}
    \bbE M(0)&=1+(D_0-1)p_0,\qquad
    \bbE S_\eta(0)=1-p_0\quad\text{for }\eta\ne0.
\end{align}

For $z\ne0$, the decoder and the joint measure use different normalizations of $S_\eta(y)$ with $\eta=\eta_z$.
The indicator in \cref{eq:characters} excludes $T_0=0$.
Conditioning the matrices on the two equations multiplies their density by $D_0$ on the constraint set.
Thus, programming the rows and multiplying by the second cosine together give weight $S_\eta(y)/(1-p_0)$ relative to the unconstrained experiment.
The algorithm sees $T_0$ only through the matrices, so this reweighting applies to its output as well.

The weight in $\calD_C$ is $S_\eta(y)/M(0)$ since the uniform term in $p_y$ has zero mean against this nontrivial character.
By \cref{eq:characters}, $|S_\eta(y)|\le S_\eta(0)\le M(0)$.
Since the flag and the first cosine have absolute value at most one, the largest possible error with ideal row sampling and exact arithmetic is
\begin{align}\label{eq:kernel-error}
    \bbE\left[S_\eta(0) \left(\frac{1}{1-p_0}-\frac{1}{M(0)}\right)\right] &\le p_0+\bbE[M(0)-1]=D_0 p_0.
\end{align}
The constant reply with $F=1$ and $y=d_x=d_r=0$ attains the left side.
For the inequality, use \cref{eq:mass} on the contribution of $1/(1-p_0)-1$ and bound $S_\eta(0)$ by $M(0)$ on the contribution of $1-1/M(0)$.
The implementation costs at most $\epsilon_V$ in a sign mean.
Since $d_C\le N$, this proves \cref{eq:joint}.

The same comparison at $y=0$ controls the flag probability.
The density of the programmed matrices relative to uniform is $S_\eta(0)/(1-p_0)$.
Its excess above one has positive part at most $M(0)/(1-p_0)-1$.
The expectation of this upper bound is $D_0p_0/(1-p_0)$ by \cref{eq:mass}.
This bounds the total variation distance.
Adding the finite row sampling error gives \cref{eq:flag-law}.
For $z=0$, the matrices are already unconstrained.
\end{proof}

Comparing a shared observable across contexts requires accounting for the private decoding data along with the public question.

\begin{lemma}[A shared Pauli]\label{lem:hiding}
Suppose $X^\ell Z^z$ lies in both $\calC(C)$ and $\calC(C')$.
For any efficient algorithm computing the reply and flag, \Cref{ass:lwe} gives the following bound.
\begin{align}\label{eq:hiding}
    |\widehat{\mu}_C(\ell,z)-\widehat{\mu}_{C'}(\ell,z)| &\le\epsilon_{\mathrm{hid}} =4N\epsilon_{\mathrm{LWE}}+8\epsilon_{\mathrm{sam}}.
\end{align}
\end{lemma}

\begin{proof}
We transform both contexts into a common experiment and track a test of the weighted sign mean.
When $F=1$, accept precisely for a positive decoded sign.
When $F=0$, output a fair bit.
The acceptance probability is $(1+\widehat{\mu}_C(\ell,z))/2$.
Fix the lift $v$ and the vector $t$, whose joint law is common to both contexts.
By \cref{eq:sign}, the decoder needs $K$ only through $w_*=Kv$.

We identify the entries of $AK$ that can vary freely for fixed $A,t,v$ and $w_*$.
When $z\ne0$, call all rows except the pivot of \cref{eq:constraints} free.
When $\ell\ne0$, choose a pivot column $j_0$ with $v_{j_0}=\pm1$ and call the other columns free.
An absent pivot leaves every row or column of its type free.
If there is a pivot column, sample $w_*$ uniformly and independently of the free columns of $K$.
Solving $Kv=w_*$ for the pivot column gives precisely a uniform $K$.
Otherwise, $w_*=0$.

The free entries determine $B'=AK$ by affine completion.
First complete the pivot column on the free rows and then the pivot row using
\begin{align}\label{eq:completion}
    B'v&=Aw_*,\qquad t^\top B'=0.
\end{align}
The equations agree at the intersection because $t^\top A=0$.
Each pivot is a unit, so completion is an affine bijection onto the solution set.

To preserve \cref{eq:completion}, we add independent LWE errors of width $\kappa$ to the free entries before completing the matrix.
Stack the errors by columns into $e$.
The perturbation is $\calM e\bmod q$, where $\calM$ is the integer linear part of completion.
Its entries lie in $\{0,1,-1\}$ since each pivot is a signed sum and the intersection uses products of two such signs.

Completion correlates the errors, whereas the verifier samples the entries of $E$ independently.
For a two-by-two matrix with $v=t=(1,-1)^\top$, changing the single free entry by $b$ changes all four entries by $b$.
We compensate for these correlations by adding a residual matrix $H$ to the completed matrix.
Conditional on $v,t$, we sample $H$ independently of the free errors and all noiseless key data.
Its law is common to both contexts.
Write $\Delta$ for a uniform bound on the conditional total variation distance between $H+\calM e$ and the implemented $E$.
This change costs at most $\Delta$ in acceptance probability.

Following Peikert~\cite{Pei10} and Micciancio and Peikert~\cite{MP12}, we subtract the contribution of the completed errors from the target Gaussian parameter.
An integer Gaussian with positive definite parameter $V$ gives weight proportional to $\exp(-\pi b^\top V^{-1}b)$ to the vector $b$.
Choose $H$ from this law with parameter
\begin{align}\label{eq:residual}
    \Sigma&=u^2 I_{a_*}-\kappa^2\calM\calM^\top.
\end{align}
By \cref{lem:convolution}, $\|\calM\|_\infty^2\le a_*$, so $\Sigma$ is positive definite.
The same lemma bounds the distance between $H+\calM e$ and the ideal independent key entries by $12a_*g_0$.
Replacing the ideal entries by the implemented law costs at most $\epsilon_{\mathrm{sam}}$ by \cref{app:sampler}.
Thus, we can take $\Delta=2\epsilon_{\mathrm{sam}}$.
Only the proof uses $\Sigma$.
The verifier samples independent entries of polynomial width $u$.

We use LWE to replace the noisy free entries by uniform values one column at a time.
Since $N\le\kappa$, a fixed sample count $m_{\max}=2(\kappa h+2\kappa+1)$ suffices at dimension $\kappa$.
For the free rows of $A$, the reduction takes the first $m$ challenge rows if $t=0$ and the first $m-1$ otherwise.
It solves for the pivot row if present and inserts the corresponding challenge vector in the selected column.

Knowing $w_*$ lets the reduction complete the matrix by \cref{eq:completion} without the challenge secret.
Conditional on $A$, the other free columns have independent secrets or independent uniform values according to their position in the hybrid.
It samples $G_{\mathrm{bin}}$ according to \cref{eq:constraints}, adds $(q/2)G_{\mathrm{bin}}W+H$ to the completed matrix and runs the flag test once.

Nonuniformity allows the reduction to use the correlated residual without sampling it.
For each replacement, fix $H$ and the other noisy columns' errors modulo $q$ as classical advice.
Given $v,t$, these residues are independent of the challenge and have the same distribution on both sides of the replacement.
They occupy at most $2mNh$ bits.
The LWE bound applies for each fixing and therefore after averaging over the exact laws.

After the last replacement, the joint law of the public question and the data needed for decoding is independent of the context.
The affine bijection sends the uniform free entries to a uniform solution of \cref{eq:completion}.
Translation by $(q/2)G_{\mathrm{bin}}W$ sends this law to the uniform distribution on
\begin{align}\label{eq:affine}
    \{B'': B''v=Aw_*,\ t^\top B''=(q/2)z^\top\}.
\end{align}
Indeed, $W\ell=0$ and $t^\top G_{\mathrm{bin}}W=z^\top$ over the binary field.
Both contexts give the same law for $(A,t,v,w_*)$ and the same conditional residual law.

Each context costs at most $\Delta+N\epsilon_{\mathrm{LWE}}$ in acceptance probability.
Summing the two costs and converting back to sign means gives $4\Delta+4N\epsilon_{\mathrm{LWE}}=\epsilon_{\mathrm{hid}}$.
All contexts and shared labels have polynomial-size descriptions.
Nonuniform security hence supplies the bound simultaneously for every such choice.
\end{proof}

We can now analyze the actual question in any CSS context containing the observable.
For two such contexts, \cref{lem:joint,lem:hiding} give the following bound with $\delta_0=\epsilon_{\mathrm{stat}}+\epsilon_{\mathrm{hid}}$.
\begin{align}\label{eq:common}
    |\widehat{\mu}_C(\ell,z)-\mu_{C'}(\ell,z)|&\le\delta_0.
\end{align}
In particular, we may take $C=\Span\{z\}$ for the actual question and choose $C'$ to include other observables of interest.

The moments of $\calD_C$ and $\calD_{C'}$ on a shared observable differ by at most $2\epsilon_{\mathrm{stat}}+\epsilon_{\mathrm{hid}}$.
For $F=1$, Parseval's identity and Cauchy--Schwarz bound their total variation distance on $k$ independent shared generators by $2^{k/2}(2\epsilon_{\mathrm{stat}}+\epsilon_{\mathrm{hid}})/2$.
The argument below only uses the individual moment estimate.

\subsection{From Pauli measurements to pseudo-states}\label{sec:correction}

To prove stabilizer positivity, we use the fact that every stabilizer projector is the average of the signed Paulis in its stabilizer group.
Such a group need not lie in a CSS context.

We extend \cref{eq:common} to any commuting family by coupling the masks in \cref{eq:mask}.
The coupling places all lifts in one CSS context and preserves each ideal mask distribution.

\begin{lemma}[Common CSS context]\label{lem:embedding}
For each commuting Pauli group on $s$ qubits there is a joint distribution of the ideal masks in \cref{eq:mask} with the following properties.
Every Pauli has its prescribed mask marginal.
For each realization, the lift $P\mapsto P\otimes Y^{y_{\mathrm{ref}}}$ respects multiplication, and the lifted operators belong up to sign to one CSS context.
\end{lemma}

\begin{proof}
For the lifts to share a CSS context, the $X$ label of each lift must be orthogonal to the $Z$ label of every lift.
Let $V$ be the binary label space of the group, with phases omitted.
It has dimension at most $s$ by nondegeneracy of the symplectic form.
For $v=(a,b)$ and $v'=(a',b')$ in $V$, the masks must therefore have inner product $a^\top b'$.
Commutation gives $a^\top b'=a'^\top b$.
Hence, $k(v)=a^\top b$ is linear on $V$ and
\begin{align}\label{eq:form}
    \delta(v,v')&=a^\top b'+k(v)k(v')
\end{align}
is an alternating bilinear form.
The term $k(v)k(v')$ accounts for the prescribed parities.

We embed $V$ into the even subspace $D=\mathbf{1}^\perp\subseteq\bbF_2^{2s+1}$ with its symplectic dot product.
This product is alternating on $D$ with trivial radical since $\mathbf{1}$ has odd weight.
Write the matrix of $\delta$ as $U+U^\top$ with $U$ strictly upper triangular.
In symplectic coordinates, mapping basis vector $j$ to $(e_j,U_{j,*}^\top)$ with each half padded to length $s$ gives a linear injection $E:V\to D$ preserving $\delta$.

A random change of symplectic basis gives each mask its required marginal law.
Choose a uniform symplectic automorphism $R_0$ of $D$ and set
\begin{align}\label{eq:coupling}
    y_{\mathrm{ref}}(v)&=R_0E(v)+k(v)\mathbf{1}.
\end{align}
Every nonzero vector extends to a symplectic basis by pairing it with a vector of product one and iterating in the orthogonal complement.
Thus, the symplectic group acts transitively on nonzero vectors.
For nonzero $v$, the vector $R_0E(v)$ is uniform on nonzero even strings.
The shift gives the prescribed parity and excludes $k(v)\mathbf{1}$.
The zero label maps to zero.

The resulting masks enforce the required orthogonality since
\begin{align}\label{eq:cross}
    y_{\mathrm{ref}}(v)^\top y_{\mathrm{ref}}(v')&=\delta(v,v')+k(v)k(v')=a^\top b'.
\end{align}
Hence, $\ell(v)^\top z(v')=0$ for every pair of lifted labels.
Take $C_{R_0}=\Span\{z(v):v\in V\}$.
All lifts lie in $\calC(C_{R_0})$ up to their signs.
Linearity of the mask map and $Y^2=I$ ensure that the extra factors multiply without phases.
A joint CSS assignment therefore respects every signed product in the original group.
\end{proof}

We now transfer the joint measures to the original $s$ qubits.
For ideal mask sampling in \cref{eq:decoded-moments}, write
\begin{align}\label{eq:moments}
    m_P&=\bbE[F D_P\mid P],\qquad p=\Pr[F=1\mid P=I]=m_I.
\end{align}
Here, $D_P$ includes $\sigma$, and $p$ is unchanged by finite sampling since the identity has mask zero.

\begin{lemma}[Common moments]\label{lem:moments}
For every commuting family there exists a nonnegative measure on its joint outcomes of mass at most one whose moment for each signed product $\pm P$ differs from $\pm m_P$ by at most $\delta_0$.
For both ideal and finite mask sampling,
\begin{align}\label{eq:flag}
    |\Pr[F=1\mid P]-p|&\le\zeta,\qquad \zeta=2\epsilon_{\mathrm{stat}}+\delta_0.
\end{align}
\end{lemma}

\begin{proof}
The coupled masks of \cref{lem:embedding} give a common context for all products.
Use its measure from \cref{lem:joint}, undo the lift signs and average over the coupling.
For each product, \cref{eq:common} bounds the error at every fixed mask.
Averaging gives the desired bound since the marginal mask law is exactly the one in \cref{eq:moments}.

The identity belongs to every context and lets us compare the flag probabilities.
For each fixed mask, \cref{eq:flag-law} compares the flag probability to the mass of the corresponding CSS measure.
Applying \cref{eq:common} to the identity compares this mass to $p$ at cost $\delta_0$.
The bound holds for every fixed mask, so it applies to the finite sampler as well.
\end{proof}

\begin{proof}[Proof of \Cref{prop:hidden}]
We need one pseudo-state whose moments, scaled by $p$, approximate the weighted means in \cref{eq:measure-flag}.
The running times follow from \cref{sec:security}, honest decoding from \cref{lem:honest} and the flag bound from \cref{eq:flag}.

We first match the ideal moments exactly by Pauli inversion on $s$ qubits.
\begin{align}\label{eq:correction-op}
    R&=2^{-s}\sum_{P\in\calP_{2^s}}m_P P.
\end{align}
Pauli orthogonality gives $\Tr(RP)=m_P$ and $\Tr R=p$.

The joint measures imply that $R$ is approximately stabilizer-positive.
For a stabilizer state $\ket{b}$ with signed stabilizer group $\calS_b$, the expectation $\bra{b}R\ket{b}$ is the average of the signed moments on $\calS_b$.
Every joint outcome defines a character on this group.
Its average is either zero or one.
Applying \cref{lem:moments} to this average gives
\begin{align}\label{eq:correction}
    \langle b|R|b\rangle&\ge-\delta_0,\qquad R_+=R+\delta_0 I,\qquad \Tr R_+=p+2^s\delta_0.
\end{align}
In particular, $R_+$ is stabilizer-positive.
If $\Tr R_+>0$, let $\widetilde{R}=R_+/\Tr R_+$.
Otherwise, $R_+=0$ since its diagonal vanishes in every stabilizer basis and these bases determine every Pauli moment.
In this case, take $\widetilde{R}$ to be the maximally mixed state.

The correction leaves each nonidentity Pauli moment unchanged by tracelessness.
Thus, $\Tr(PR_+)=m_P$ and $|\Tr(P\widetilde{R})|\le1$ give
\begin{align}\label{eq:moment-error}
    \bigl|m_P-p\Tr(P\widetilde{R})\bigr|
    &=2^s\delta_0\bigl|\Tr(P\widetilde{R})\bigr|\le 2^s\delta_0.
\end{align}
For the identity, the error is zero.
Finite mask sampling changes each weighted sign mean by at most $\epsilon_{\mathrm{mask}}$, since the product $F D_P$ lies in $[-1,1]$.
This gives \cref{eq:measure-flag} with $\epsilon_{\mathrm{mom}}=2^s\delta_0+\epsilon_{\mathrm{mask}}$.

The choice of $\kappa$ offsets the correction factor $2^s$ and the sum over $2^n$ statements.
Since $\kappa\ge l$, each fixed polynomial-size family gives reductions of size $\poly(\kappa)$, uniformly over contexts and labels by \cref{lem:hiding}.
By \cref{eq:gauss-params}, $q^\kappa 2^{N-m}\le 2^{-2\kappa}$.
The errors from sampling, decoding and the finite masks are at most $\poly(\kappa)2^{-\kappa}$.
Thus, $\delta_0$ and $\zeta$ are at most $\poly(\kappa)2^{-\kappa^\beta}$ by \cref{eq:joint,eq:hiding,eq:flag}.
Using $\kappa^\beta\ge 2(s+l)$ and $s\ge n$ gives
\begin{align}\label{eq:security}
    2^{n}J\epsilon_*&\le\poly(\kappa)\,2^{n+s-\kappa^\beta}
    \le\poly(l)\,2^{-2l}.
\end{align}
Here, $\epsilon_*=\zeta+\epsilon_{\mathrm{mom}}$ as in \cref{eq:side}.
\end{proof}

For a linear score $H=\sum_P c_P P$ with $\ell_1(H)\le B_0$, we have $|\Tr H|\le 2^s B_0$.
If every pseudo-state has score at least $g\ge0$, then $\Tr(HR_+)\ge g\Tr R_+$, so
\begin{align}\label{eq:weighted}
    \sum_P c_P m_P &=\Tr(H R_+)-\delta_0\Tr H \ge gp-B_0\,2^s\delta_0.
\end{align}
Finite mask sampling costs at most another $B_0\epsilon_{\mathrm{mask}}$.
For the circuit-history score constructed next, \cref{app:precision} reduces the factor $2^s$ in \cref{eq:weighted}.

\section{A circuit-history test for pseudo-states}\label{sec:history}

We construct the circuit-history score $S_x$ of \cref{prop:history} with an energy gap that applies to the pseudo-states in \cref{prop:hidden}.
On a YES instance, the honest prover can prepare a state of score at most $G$.
On a NO instance, every pseudo-state has score at least $2G$.

The usual Feynman--Kitaev propagation terms can fail in two ways on a pseudo-state.
Negative propagation energy can cancel the penalty for a rejecting output.
Even when a propagation projector has expectation zero, the pseudo-state can have nonzero blocks between the projector's range and kernel.
The history may then violate the gate relation.

\subsection{Construction and completeness}\label{sec:construction}

We augment the Feynman--Kitaev Hamiltonian~\cite{KSV02,KKR04} with projectors that test individual auxiliary registers against prescribed pure states.
The gate projectors determine which states to test.

We amplify the decision circuit to make the output error small on every promised input of length $n$.
The $\ndata\ge n$ data qubits start in $\ket{x0^{\ndata-n}}$.
A fixed sequence of controlled-NOT gates copies $x$ to the inputs of an odd number $r_0$ of repetitions.
We run them independently and compute the majority reversibly.
The majority error is at most $\exp(-r_0/18)$ by Hoeffding's inequality~\cite{Hoe63}.
Write $U_T\cdots U_1$ for the amplified circuit, including the copying gates and an exact decomposition of the reversible majority.
Each gate acts on at most two qubits, $T\ge2$, and the output qubit $o$ accepts on outcome one.

The honest history state pairs each computation step with a unary clock reading.
The clock qubits $c_1,\ldots,c_T$ encode $\ket{t}=\ket{1^t0^{T-t}}$ for $0\le t\le T$.
Let $\ket{\psi_0}=\ket{x0^{\ndata-n}}$ and $\ket{\psi_t}=U_t\cdots U_1\ket{\psi_0}$.
With $\ket{v_t}=\ket{t}\ket{\psi_t}$, the history state is $(T+1)^{-1/2}\sum_{t=0}^T\ket{v_t}$.

Diagonal projectors check the clock, input and output.
A legal clock has no adjacent $01$.
Its first bit is zero only initially and its last bit is one only at time $T$.
Setting $x_j=0$ for $j>n$ as in \cref{eq:input-penalty}, we use
\begin{align}\label{eq:diag}
    H_{\mathrm{diag}}(x)&=\sum_{j=1}^{T-1}\Pi_{01}^{c_j c_{j+1}}
    +\sum_{j=1}^{\ndata}\Pi_0^{c_1}\Pi_{1-x_j}^j+\Pi_1^{c_T}\Pi_0^o.
\end{align}
Only the input penalty in the second sum depends on $x$.

The propagation projector $H_t$ tests whether $U_t$ relates the amplitudes at times $t-1$ and $t$.
Its local register $L_t$ contains the gate data and the sites among $c_{t-1},c_t,c_{t+1}$ that are present.
Write $d_t$ for its dimension.
The local clock patterns $a_t,b_t$ at the two times are $100,110$ in the interior, $00,10$ at the first step and $10,11$ at the last.
The range of $H_t$ has the orthonormal basis
\begin{align}\label{eq:range}
    \frac{|a_t\rangle|z\rangle-|b_t\rangle U_t|z\rangle}{\sqrt{2}},
\end{align}
where $z$ ranges over the computational basis of the gate data.
Complete the basis of $L_t$ with the corresponding plus vectors and the computational basis at all other local clock patterns.

For a unit vector $\ket{u}$ on a local register $L$ of dimension $d$, the target auxiliary state is its complex conjugate $\ket{\overline{u}}$ in the computational basis.
The honest prover prepares this state in each of $M$ registers $A_1,\ldots,A_M$.
The auxiliary penalty is the average of the projectors onto the orthogonal complement of the target state,
\begin{align}\label{eq:auxiliary}
    H_{\mathrm{aux}}(u)&=\frac1M\sum_{b=1}^M\bigl(I-\ketbra{\overline{u}}{\overline{u}}\bigr)_{A_b}.
\end{align}
The verifier samples terms from the Pauli expansion of this penalty as part of the score in \cref{sec:messages}.
Each such term acts on at most one auxiliary register.

The range vectors in \cref{eq:range} determine the diagonal blocks that contribute to the propagation energy.
To control the off-diagonal blocks as well, we include superpositions of each range vector with the other basis vectors.
Let $u_1,\ldots,u_d$ be an orthonormal eigenbasis of a projector $H$ on $L$, with the first $r$ vectors spanning its range.
For $\alpha>0$, we define the set of test vectors by
\begin{align}\label{eq:vectors}
    \calU(H)&=\{u_i:1\le i\le r\}\cup\left\{\frac{u_i+\omega\alpha u_j}{\sqrt{1+\alpha^2}}: 1\le i\le r,\ 1\le j\le d,\ j\ne i,\ \omega^4=1\right\},
\end{align}
where the four choices of $\omega$ let us isolate each off-diagonal block by polarization.
Use the basis specified by \cref{eq:range} to form $\calU_t=\calU(H_t)$.
For each $u\in\calU_t$, let $H_{\mathrm{aux}}(t,u)$ act on a separate group of $M$ registers of dimension $d_t$.

The auxiliary energy enters the squared error bound in \cref{lem:bell} with coefficient $2d_t$.
We therefore give each auxiliary group at gate $t$ weight $2wd_t$ for a common $w>0$ and define the score
\begin{align}\label{eq:score}
    S_x&=H_{\mathrm{diag}}(x)+\sum_{t=1}^T H_t
        +2w\sum_{t=1}^T d_t\sum_{u\in\calU_t}H_{\mathrm{aux}}(t,u).
\end{align}
Each projector acts on at most five of the $s=\ndata+T+M\sum_t|\calU_t|\log_2 d_t$ qubits.

We choose $\alpha$ to limit the accumulated propagation error and $w$ to offset negative propagation energies.
Since $L_t$ contains at most five qubits, we can bound $d_t$ by $Q$ and set
\begin{align}\label{eq:history-params}
    Q&=32,\qquad C_0=100Q^2,\qquad \alpha=\frac{1}{16C_0(T+1)^2},\qquad w=\frac{4TQ^2}{\alpha^2}.
\end{align}
Increase $r_0$ until $2^{-\lfloor r_0/18\rfloor}\le\alpha^2/16$ for the resulting $T$.
Since $T$ grows polynomially in $r_0$ and the original circuit size, polynomially many copies suffice for all promised inputs of length $n$.

The honest auxiliary state has zero energy in \cref{eq:auxiliary} for every $M$.
For soundness, we choose $M$ so that the corrections $wd_t(d_t-1)/M$ from \cref{lem:bell} sum to at most $\alpha^2/16$ over all auxiliary groups.
Using $|\calU_t|\le4d_t^2$, we set
\begin{align}\label{eq:aux-gap}
    L_*&=\sum_t|\calU_t|d_t^2\le4TQ^4,\qquad
    M=\left\lceil\frac{16wL_*}{\alpha^2}\right\rceil,\qquad
    G=\frac{\alpha^2}{4}.
\end{align}

The verifier can compute the Pauli expansion of $S_x$ before learning $x$, apart from the signs in the input test.
Each $H_{\mathrm{aux}}(t,u)$ contributes at most $1+M(d_t^2-1)$ terms after collecting the identity terms within the group.
Each Pauli coefficient of a rank-one projector has magnitude at most $1/d_t$, so $\ell_1(H_{\mathrm{aux}}(t,u))\le 1+d_t\le2d_t$.
Each diagonal projector has coefficient norm one.
Pauli orthogonality and Cauchy--Schwarz give $\ell_1(H_t)\le d_t$.
Hence, we can take
\begin{align}\label{eq:bound}
    \sum_k |a_k(x)|&\le B=\ndata+T+TQ+4wL_*.
\end{align}
The gate entries are algebraic of bounded degree and the local calculations have constant dimension.
Thus, we can list the expansion in polynomial time and evaluate the coefficients to any polynomial number of bits.
All auxiliary terms are fixed by the circuit, so \cref{eq:input-penalty} gives the required independence of the coefficient magnitudes.

On a YES instance, only the output test contributes to the energy of the ideal honest state.
The history starts with the correct input and uses only legal clock strings.
Only times $t-1$ and $t$ have the local patterns in \cref{eq:range}, and their amplitudes are related by $U_t$, so $H_t$ annihilates the history.
Every auxiliary register is in its prescribed state.
The uniform clock and the amplified error bound give an output penalty of at most $\alpha^2/[16(T+1)]$.

The honest prover prepares the joint state to trace norm error $\alpha^2/(8B)$.
By \cref{eq:bound}, this increases the score by at most $\alpha^2/8$, so the total is at most $3\alpha^2/16<G$.
To prepare the uniform clock, initialize its qubits to zero and use a fixed leading one.
At site $j$, conditioned on the preceding bit being one, rotate $\ket{0}$ to a state with nonnegative amplitudes and zero-outcome probability $1/(T-j+2)$.
After the first zero, the remaining bits stay zero.
The first zero at each possible position and the all-ones string each have probability $1/(T+1)$.
Controlled application of $U_t$ on $c_t=1$ in increasing time order produces the history.

The prover can synthesize the required rotations efficiently since they have constant dimension and efficiently computable entries.
For a gate $V$ with its controls included, we measure the error of an implementation $V'$ by $\min_{\phi\in\bbR}\|V'-e^{i\phi}V\|_\infty$.
This choice preserves the relative phase of the control branches.
The minimizing phases compose to a global phase.
Telescoping the circuit bounds the trace norm error by twice the sum of the individual errors.
At fixed dimension, Solovay--Kitaev synthesis on determinant-one representatives has cost polynomial in the logarithm of the inverse error~\cite{DN06}.

\subsection{Bounding the propagation blocks}\label{sec:blocks}

Fix a pseudo-state $\rho$ on the history and auxiliary registers.
Let $H$ be a gate projector on a local register $L$ of dimension $d$, and let $R$ be any subset of the remaining history qubits.
We use the auxiliary tests to bound the operator norm of $(H\otimes I_R)\rho_{LR}$.
The energy $\Tr(H\rho_L)$ depends only on the traces of the diagonal blocks in the range of $H$.
Propagation requires control of the full block rows, independent of the dimension of $R$.

For a stabilizer-positive operator, the trace controls the operator norm independently of dimension.
Liu and Liu~\cite[proof of Theorem~1]{LL26} proved a stronger estimate in their analysis of the inradius of the stabilizer polytope.
In the dual formulation of Zurel and Davis~\cite{ZD26}, their bound gives $\Tr(A^2)<2.181847$ and hence $\|A\|_\infty<\sqrt{2.181847}$ for $A\in\Lambda_k$.
We prove the estimate below using moment identities that also apply to the approximate data in \cref{app:approx}.

\begin{lemma}[Norm bound]\label{lem:norm}
Every stabilizer-positive operator $A$ satisfies
\begin{align}\label{eq:norm}
    \|A\|_\infty&\le (1+\sqrt{2})\Tr A.
\end{align}
\end{lemma}

\begin{proof}
We use the complex projective $3$-design property of qubit stabilizer states~\cite[Corollary~1]{KG15}.
It also follows from the unitary $3$-design property of the multiqubit Clifford group proved independently by Webb~\cite{Webb16} and Zhu~\cite{Zhu17}.
For a uniform stabilizer projector $\sigma_s=\ketbra{s}{s}$ in dimension $D$ and $1\le k\le3$, we have
\begin{align}\label{eq:design}
    \bbE_s\,\sigma_s^{\otimes k} &=\frac{\sum_{\pi\in S_k} W_\pi}{D(D+1)\cdots(D+k-1)},
\end{align}
where $W_\pi$ permutes the tensor factors according to $\pi$.
We verify this identity directly in \cref{app:approx}.

Stabilizer positivity lets us weight the uniform law by $\Tr(A\sigma_s)$.
If $\Tr A=0$, the diagonal of $A$ vanishes in every stabilizer basis, so $A=0$ by Pauli orthogonality.
Otherwise, normalize $A$ to trace one and use the probability density $p(s)=D\Tr(A\sigma_s)$.
For any unit vector $\ket{\psi}$, put $x_s=|\braket{\psi}{s}|^2$ and $F=\bra{\psi}A\ket{\psi}$.
Contracting \cref{eq:design} against $A$ and one or two copies of $\ketbra{\psi}{\psi}$ gives
\begin{align}\label{eq:averages}
    \bbE_p x_s&=\frac{1+F}{D+1}, \qquad \bbE_p x_s^2=\frac{2+4F}{(D+1)(D+2)}.
\end{align}

The global Clifford classical-shadow estimator $f_s=(D+1)x_s-1$ for the overlap with $\ket{\psi}$~\cite{HKP20} gives a dimension-independent bound on $F$.
By \cref{eq:averages}, $\bbE_p f_s=F$ and
\begin{align}\label{eq:variance}
    F^2&\le\bbE_p f_s^2=\frac{D(1+2F)}{D+2}\le 1+2F.
\end{align}
The quadratic inequality puts $F$ between $1-\sqrt{2}$ and $1+\sqrt{2}$.
Maximizing $|F|$ and restoring the trace proves the claim.
\end{proof}

The norm bound applies after postselection on a joint Pauli outcome, even one of weight zero.
We use the unnormalized form of closure under Pauli measurements~\cite[Lemma~1]{ZOR20}.
Each joint outcome projector is a sum of orthogonal stabilizer projectors.
Tensoring each summand with a stabilizer projector on the remaining register preserves this property.
Thus, postselection followed by partial trace preserves stabilizer positivity, as does partial trace alone by summing over outcomes.

For a general test vector $\ket{u}$, the block $\bra{u}\rho_{LR}\ket{u}$ need not be stabilizer-positive.
We approximate it by a stabilizer-positive operator obtained by Bell postselection.
The error bound must hold even when the auxiliary projector itself has negative expectation in $\rho$.

\begin{lemma}[Conditional blocks]\label{lem:bell}
Let $\rho$ be a pseudo-state and let $\ket{u}$ be a unit vector on a register $L$ of dimension $d$.
Let $H_{\mathrm{aux}}(u)$ act on the $M$ auxiliary registers in \cref{eq:auxiliary}.
There is a nonnegative $\epsilon_u$ satisfying
\begin{align}\label{eq:penalties}
    \epsilon_u^2&=2d\Tr\bigl(H_{\mathrm{aux}}(u)\rho\bigr)+\frac{d(d-1)}{M}.
\end{align}
For every register $R$ disjoint from $L$ and these auxiliary registers, the block $D_u=\bra{u}\rho_{LR}\ket{u}$ satisfies
\begin{align}\label{eq:bell-bound}
    \Tr D_u&\ge -\epsilon_u,\qquad
    \|D_u\|_\infty\le 3\bigl(\Tr D_u+2\epsilon_u\bigr).
\end{align}
\end{lemma}

\begin{proof}
With an independent copy of $\ket{\overline{u}}$, postselecting on the Bell state $\ket{\Phi}=d^{-1/2}\sum_{z=0}^{d-1}\ket{z,z}$ gives $D_u/d$ by \cref{eq:overview-bell}~\cite{BRLG13}.
For arbitrary correlations, we average over the choice of auxiliary register and rescale by $d$,
\begin{align}\label{eq:bell}
    T_u&=\frac dM\sum_{b=1}^M \langle\Phi|_{L A_b}\rho_{L A_b R}|\Phi\rangle_{L A_b}.
\end{align}
Each Bell projector is a stabilizer projector, so $T_u$ is stabilizer-positive.

To compare $T_u$ with $D_u$, expand both projectors in the Pauli basis.
For $P\in\calP_d$, write
\begin{align}\label{eq:empirical}
    \mu_P&=\bra{u}P\ket{u},\qquad
    Z_P=\frac1M\sum_{b=1}^M(P^{\mathsf{T}})_{A_b},\qquad
    X_P=Z_P-\mu_P I.
\end{align}
The expansions $\ketbra{\Phi}{\Phi}=d^{-2}\sum_P P\otimes P^{\mathsf{T}}$ and $\ketbra{u}{u}=d^{-1}\sum_P\mu_P P$ give
\begin{align}\label{eq:bell-error}
    T_u-D_u&=\frac1d\sum_{P\in\calP_d} \Tr_{L A_1\cdots A_M} \bigl[P_L X_P\rho_{L A_1\cdots A_M R}\bigr].
\end{align}

For a fixed $P$, measure $P_L$ and all $(P^{\mathsf{T}})_{A_b}$ jointly.
For each outcome $z$, let $\sigma_z$ be the sign on $L$ and $m_z$ the mean of the signs on the auxiliary registers.
The unnormalized conditional operator $\tau_z$ on $R$ is stabilizer-positive, so $\|\tau_z\|_\infty\le3\Tr\tau_z$ by \cref{lem:norm}.
Before the factor $1/d$, the summand for $P$ in \cref{eq:bell-error} is $\sum_z\sigma_z(m_z-\mu_P)\tau_z$.
Its absolute trace and one third of its operator norm are both at most $\sum_z|m_z-\mu_P|\Tr\tau_z$.
Since the traces form a probability distribution, Cauchy--Schwarz bounds this sum by $\sqrt{\sum_z(m_z-\mu_P)^2\Tr\tau_z}=\sqrt{\Tr(X_P^2\rho)}$.

Applying Cauchy--Schwarz across the $d^2$ Paulis cancels the factor $1/d$ in \cref{eq:bell-error} and gives
\begin{align}\label{eq:deviation}
    \max\left\{|\Tr(T_u-D_u)|,\frac13\|T_u-D_u\|_\infty\right\}
        &\le \frac1d\sum_{P\in\calP_d}\sqrt{\Tr(X_P^2\rho)}
        \le \sqrt{\sum_{P\in\calP_d}\Tr(X_P^2\rho)}.
\end{align}

The auxiliary energy controls this sum of second moments.
Pauli orthogonality gives $\sum_P\mu_P^2=d$ and $\sum_P\mu_P P^{\mathsf{T}}=d\ketbra{\overline{u}}{\overline{u}}$.
The terms in $\sum_P Z_P^2$ with equal register indices contribute $d^2 I/M$.
For distinct indices $b,c$, the cross terms combine into a multiple of the swap $\mathrm{SWAP}_{bc}$ of $A_b$ and $A_c$,
\begin{align}\label{eq:swap-pauli}
    \sum_{P\in\calP_d}(P^{\mathsf{T}})_{A_b}(P^{\mathsf{T}})_{A_c}
       &=\sum_{P\in\calP_d}P_{A_b}P_{A_c}=d\,\mathrm{SWAP}_{bc}.
\end{align}
Collecting terms gives
\begin{align}\label{eq:swap-deviation}
    \sum_{P\in\calP_d} X_P^2
       &=2d H_{\mathrm{aux}}(u)+\frac{d(d-1)}{M}I
          -\frac{2d}{M^2}\sum_{b<c}(I-\mathrm{SWAP}_{bc}).
\end{align}
Products of Bell states on corresponding qubit pairs form a stabilizer eigenbasis of $\mathrm{SWAP}_{bc}$.
In this basis $I-\mathrm{SWAP}_{bc}$ has eigenvalues zero and two, so its expectation in $\rho$ is nonnegative.
It follows that $\epsilon_u$ in \cref{eq:penalties} is well defined and $\sum_P\Tr(X_P^2\rho)\le\epsilon_u^2$.
By \cref{eq:deviation}, $|\Tr(T_u-D_u)|\le\epsilon_u$ and $\|T_u-D_u\|_\infty\le3\epsilon_u$.
Since $\Tr T_u\ge0$ and $\|T_u\|_\infty\le3\Tr T_u$, both bounds in \cref{eq:bell-bound} follow.
\end{proof}

Applying \cref{lem:bell} to the range vectors bounds the propagation energy from below.
Applying it also to their perturbations controls the full block rows.

\begin{lemma}[Propagation blocks]\label{lem:polarization}
Let $H$ and $\calU(H)$ be as in \cref{eq:vectors} and let $\rho$ be a pseudo-state on the history and auxiliary registers.
Set $h=\Tr(H\rho_L)$ and $\epsilon=(\sum_{u\in\calU(H)}\epsilon_u^2)^{1/2}$ with $\epsilon_u$ as in \cref{lem:bell}.
Then $h+d\epsilon\ge\epsilon$.
If $h+d\epsilon\le\alpha^2$, then for every subset $R$ of the remaining history qubits,
\begin{align}\label{eq:polarization}
    \|(H\otimes I_R)\rho_{LR}\|_\infty&\le 24d\alpha.
\end{align}
\end{lemma}

\begin{proof}
Write $D_{ij}=\bra{u_i}\rho_{LR}\ket{u_j}$ and $\pi_i=\Tr D_{ii}$.
For $i\le r$, \cref{lem:bell} gives $\pi_i\ge-\epsilon_{u_i}\ge-\epsilon$.
If $r<d$, summing over the range gives $h+d\epsilon=\sum_{i=1}^r\pi_i+d\epsilon\ge(d-r)\epsilon\ge\epsilon$.
If $r=d$, then $H=I$ and $h+d\epsilon=1+d\epsilon\ge\epsilon$.

Now suppose $h+d\epsilon\le\alpha^2$, so $\epsilon\le\alpha^2$.
For $\alpha\ge1$, \cref{eq:polarization} follows directly from $\|\rho_{LR}\|_\infty\le3$ by \cref{lem:norm}.
It remains to consider $\alpha<1$.
For $i\le r$, bounding the other $r-1$ terms in $h$ from below gives $\pi_i\le h+(r-1)\epsilon\le\alpha^2$.
Hence \cref{eq:bell-bound} gives $\|D_{ii}\|_\infty\le9\alpha^2$.
For every $j$, \cref{lem:norm} applied to $\rho_L$ gives $\pi_j\le3$.

Polarization isolates an off-diagonal block from the four corresponding conditional blocks.
For $i\le r$ and $j\ne i$, put $v_\omega=(u_i+\omega\alpha u_j)/\sqrt{1+\alpha^2}$.
The coefficient of $\omega$ in the quadratic form $(1+\alpha^2)D_{v_\omega}$ is $\alpha D_{ij}$.
Thus, $D_{ij}=(1+\alpha^2)(4\alpha)^{-1}\sum_{\omega^4=1}\overline{\omega}D_{v_\omega}$.
The four traces sum to $4(\pi_i+\alpha^2\pi_j)/(1+\alpha^2)$.
Applying \cref{lem:bell} to the four vectors and using $\alpha\le1$ gives
\begin{align}\label{eq:offdiag}
    \|D_{ij}\|_\infty &\le \frac{3}{\alpha} \bigl(\pi_i+\alpha^2\pi_j+2\epsilon(1+\alpha^2)\bigr) \le 24\alpha.
\end{align}
The projected operator has at most $d$ block rows and columns.
Cauchy--Schwarz bounds its norm by $d$ times the largest block norm.
\end{proof}

\subsection{Soundness}\label{sec:propagation}

On a NO instance, a low score would force the history to have appreciable overlap with the correct final state $\ket{v_T}$.
Since the amplified circuit rejects with high probability, this overlap would incur a large output penalty.

Suppose a pseudo-state $\rho$ has score at most $2G$.
Write $d_{\mathrm{diag}}=\Tr(H_{\mathrm{diag}}(x)\rho)$ and $h_t=\Tr(H_t\rho)$.
For each gate $t$, let $\epsilon_t^2=\sum_{u\in\calU_t}\epsilon_u^2$, where $\epsilon_u$ refers to the auxiliary group $(t,u)$.
By \cref{eq:penalties}, each $w\epsilon_u^2$ equals the energy of that group in \cref{eq:score} plus $wd_t(d_t-1)/M$.
Summing over the groups gives
\begin{align}\label{eq:aux-energy}
    d_{\mathrm{diag}}+\sum_t h_t+w\sum_t\epsilon_t^2
        &=\Tr(S_x\rho)+\frac{w}{M}\sum_t|\calU_t|d_t(d_t-1)
        \le 2G+\frac{wL_*}{M}.
\end{align}
To apply \cref{lem:polarization} at each gate, we need an upper bound on $h_t+d_t\epsilon_t$.
Completing the square gives $d_t\epsilon_t\le w\epsilon_t^2+d_t^2/(4w)$.
Since $d_t\le Q$, \cref{eq:aux-energy} gives
\begin{align}\label{eq:energy}
    d_{\mathrm{diag}}+\sum_t(h_t+d_t\epsilon_t)
        &\le 2G+\frac{wL_*}{M}+\frac{TQ^2}{4w}
        \le \frac{5\alpha^2}{8}.
\end{align}
The last inequality uses $2G=\alpha^2/2$ and the choices of $M$ and $w$ in \cref{eq:history-params,eq:aux-gap}, which bound each error term by $\alpha^2/16$.
Stabilizer positivity gives $d_{\mathrm{diag}}\ge0$, and \cref{lem:polarization} gives $h_t+d_t\epsilon_t\ge\epsilon_t\ge0$.
Thus each term on the left is at most $\alpha^2$, so \cref{eq:polarization} applies at every gate.

Projecting onto the kernel of $H_t$ changes each relevant marginal by at most $48Q\alpha$ in operator norm.
Let $\sigma$ be its marginal on $L_t$ and any subset of the remaining history qubits.
With $K_t=I-H_t$, Hermiticity and \cref{eq:polarization} give
\begin{align}\label{eq:transition}
    \|\sigma-K_t\sigma K_t\|_\infty &=\|H_t\sigma+K_t\sigma H_t\|_\infty \le 48Q\alpha.
\end{align}
For every $D$ satisfying $K_t D K_t=0$, trace duality gives $|\Tr(D\sigma)|\le48Q\alpha\|D\|_1$.

The probabilities $p_t$ of successive legal clock strings differ by at most $C_0\alpha$.
Trace out the data qubits outside the gate and take $D=(\ketbra{t}{t}-\ketbra{t-1}{t-1})\otimes I_{\mathrm{gate}}$.
The exterior clock bits agree, and $K_t$ projects onto the plus vectors on the two selected patterns.
Unitarity gives equal matrix elements of the two clock projectors between any two plus vectors.
Thus, $K_t D K_t=0$ and $\|D\|_1\le2Q$.
Tracing out the unused data keeps this bound independent of $\ndata$.

The clock and input tests then force appreciable overlap with the correct initial state.
Every illegal clock string contains an adjacent $01$, so $\sum_{t=0}^T p_t\ge1-d_{\mathrm{diag}}$.
Comparing $p_0$ with the average gives $p_0\ge(1-d_{\mathrm{diag}})/(T+1)-TC_0\alpha$.
Write $F_t=\bra{v_t}\rho_{\mathrm{hist}}\ket{v_t}$ for the overlap at time $t$, where $\rho_{\mathrm{hist}}$ is the full history marginal.
At time zero, every data string other than $x0^{\ndata-n}$ violates an input constraint in \cref{eq:diag}.
Nonnegative computational basis probabilities therefore give $F_0\ge p_0-d_{\mathrm{diag}}$.

The overlap $F_t$ also changes by at most $C_0\alpha$ per step.
On the full history register, take $D=\ketbra{v_t}{v_t}-\ketbra{v_{t-1}}{v_{t-1}}$.
The range vectors in \cref{eq:range} give $K_t\ket{v_t}=K_t\ket{v_{t-1}}$, so $K_t D K_t=0$ and $\|D\|_1=2$.
Telescoping from $F_0$ now gives
\begin{align}\label{eq:lower}
    F_T&\ge \frac{1-d_{\mathrm{diag}}}{T+1}-d_{\mathrm{diag}}-2TC_0\alpha \ge \frac{3}{4(T+1)}.
\end{align}

On a NO instance, the small output penalty forces $F_T$ below $3/[4(T+1)]$.
Let $J_{\mathrm{rej}}=\Pi_1^{c_T}\Pi_0^o$ and $\ket{v'}=J_{\mathrm{rej}}\ket{v_T}$.
Amplification gives $\|v_T-v'\|\le\alpha/4$.
Postselecting these two bits leaves a stabilizer-positive operator of trace at most $d_{\mathrm{diag}}$.
Reinserting the fixed bits preserves its norm.
By \cref{lem:norm}, $\|J_{\mathrm{rej}}\rho_{\mathrm{hist}}J_{\mathrm{rej}}\|_\infty\le3d_{\mathrm{diag}}$ and $\|\rho_{\mathrm{hist}}\|_\infty\le3$.
It follows that
\begin{align}\label{eq:upper}
    F_T&\le 3d_{\mathrm{diag}}+6\|v_T-v'\| \le 3\alpha^2+\frac{3\alpha}{2} <\frac{3}{4(T+1)}.
\end{align}
This contradicts \cref{eq:lower} and proves the soundness bound of \Cref{prop:history}.

\appendix
\crefalias{section}{appendix}
\crefalias{subsection}{appendix}
\crefalias{subsubsection}{appendix}
\Needspace{9\baselineskip}
\section{Gaussian completion and sampling}\label{app:gaussian}

The proof of \cref{lem:hiding} must reproduce the verifier's independent key noise $E$.
Completion maps the LWE errors $e$ on the free entries to a perturbation $\calM e$ whose entries can be correlated.
We show that for a suitable residual $H$ independent of $e$, the law of $H+\calM e$ is close to the target product Gaussian.
This is a special case of the linear transformation theorem for discrete Gaussians of Genise et al.~\cite[Theorem~1]{GMPW20}.
We give a direct proof to obtain an explicit total variation bound.

\subsection{Gaussian completion}\label{app:completion}

With $a_*=mN$, the choice $u^2=2a_*\kappa^2$ ensures $\Sigma\succ0$ in \cref{eq:residual}.
We vectorize matrices by columns.
For positive definite $V$ of order $k$, let $D_V$ assign mass proportional to $\exp(-\pi x^\top V^{-1}x)$ on $\bbZ^k$.
By \cref{eq:gauss-choice}, $g_0=\exp(-\pi\kappa^2/2)$ satisfies $a_*g_0\le1/12$.

\begin{lemma}[Gaussian completion]\label{lem:convolution}
Fix $v,t$ in the completion of \cref{eq:completion}.
Let $f$ be the number of free entries and $\calM\in\bbZ^{a_*\times f}$ the linear part of the completion.
Then $\|\calM\|_\infty^2\le a_*$ and $\Sigma=u^2I_{a_*}-\kappa^2\calM\calM^\top$ is positive definite.
For independent $H\sim D_\Sigma$ and $e\sim D_{\kappa^2 I_f}$,
\begin{align}\label{eq:convolution}
    d_{\mathrm{TV}}\left(H+\calM e,D_{u^2 I_{a_*}}\right)&\le 12a_*g_0.
\end{align}
\end{lemma}

\begin{proof}
We bound $\|\calM\|_\infty$ by separating the row and column extensions.
Up to permutation, the row extension $P$ appends a signed sum of the free rows with coefficients $c$.
Thus, $P^\top P=I+cc^\top$ with $\|c\|_2^2\le m-1$.
The column extension $Q$ has the same form with $N$ in place of $m$.
An absent pivot gives the identity map.
A perturbation $E_0$ extends to $PE_0Q^\top$ since the affine term involving $Kv$ cancels.
Hence,
\begin{align}\label{eq:extension}
    \calM&=Q\otimes P,\qquad \|\calM\|_\infty^2\le mN=a_*.
\end{align}
It follows that $(u^2/2)I_{a_*}\preceq\Sigma\preceq u^2I_{a_*}$.

Completing the square isolates the target Gaussian weight at each $z\in\bbZ^{a_*}$.
Assume $f>0$, since the claim is immediate for $f=0$.
The pairs giving $z$ have the form $(H,e)=(z,0)+(-\calM e,e)$, where the second term ranges over the integer kernel of $[I\ \calM]$.
Define the parameter $T$ and center $c_z$ by
\begin{align}\label{eq:conditional}
    T&=(\kappa^{-2}I_f+\calM^\top\Sigma^{-1}\calM)^{-1}
    =\kappa^2 I_f-\frac{\kappa^4}{u^2}\calM^\top\calM,\qquad
    c_z=\frac{\kappa^2}{u^2}\calM^\top z.
\end{align}
Substitution of \cref{eq:residual} verifies the second expression for $T$ and gives
\begin{align}\label{eq:square}
    \frac{\|e\|_2^2}{\kappa^2}+(z-\calM e)^\top\Sigma^{-1}(z-\calM e)
    &=\frac{\|z\|_2^2}{u^2}+(e-c_z)^\top T^{-1}(e-c_z).
\end{align}
Here, $T^{-1}$ is the quadratic form on the kernel in the free coordinates $e$.

Summing over $e$ gives mass proportional to $\exp(-\pi\|z\|_2^2/u^2)Z_T(c_z)$, where for $c\in\bbR^k$ we write
\begin{align}\label{eq:partition}
    Z_V(c)&=\sum_{x\in\bbZ^k} \exp\left(-\pi(x-c)^\top V^{-1}(x-c)\right).
\end{align}

It suffices to show that $Z_T(c_z)$ is nearly independent of $z$.
By \cref{eq:extension,eq:conditional}, $T\succeq(\kappa^2/2)I_f$.
For any $k\le a_*$ and $V\succeq(\kappa^2/2)I$, we claim the uniform bound
\begin{align}\label{eq:gaussian-mass}
    \left|\frac{Z_V(c)}{\sqrt{\det V}}-1\right| &\le (1+3g_0)^k-1\le 6a_*g_0.
\end{align}
To isolate the dependence on $c$, we use the Fourier expansion
\begin{align}\label{eq:poisson}
    \frac{Z_V(c)}{\sqrt{\det V}} &=\sum_{j\in\bbZ^k} \exp(-\pi j^\top Vj)\exp(2\pi i j^\top c).
\end{align}
Shifting the unit cubes to tile $\bbR^k$ gives the coefficients by the Gaussian Fourier transform.
The nonconstant coefficients have absolute sum at most $(1+2\sum_{j\ge1}g_0^{j^2})^k-1$.
The geometric bound $2\sum_{j\ge1}g_0^{j^2}\le3g_0$ and $\exp(3kg_0)-1\le6kg_0$ for $3kg_0\le1/4$ give \cref{eq:gaussian-mass}.

Normalizing the convolution gives the claimed total variation bound.
By \cref{eq:gaussian-mass}, the multiplier $Z_T(c_z)/\sqrt{\det T}$ and its mean under the target law lie in $[1-\delta,1+\delta]$ for $\delta=6a_*g_0\le1/2$.
Dividing by this mean gives a relative density within $2\delta/(1-\delta)$ of one.
Thus, the total variation distance is at most $\delta/(1-\delta)\le12a_*g_0$, also after reduction modulo $q$.
\end{proof}

\subsection{Finite-precision sampling}\label{app:sampler}

The verifier samples the $a_*$ entries of $E$ independently from a finite approximation to the discrete Gaussian of width $u$.
Truncating each entry to $|j|\le\kappa u$ ensures $\|E\|_{\max}\le B_E$ and costs at most $3g_0$ in total variation per entry.
Indeed, on the tail the weight is at most $g_0\exp(-\pi j^2/(2u^2))$, and \cref{eq:gaussian-mass} gives $Z_{2u^2}(0)/Z_{u^2}(0)\le\sqrt{2}(1+3g_0)/(1-3g_0)\le3$.

The verifier approximates each weight by a nonnegative dyadic to $b_{\mathrm{prec}}$ bits of absolute precision in polynomial time.
It normalizes the weights and rounds cumulative probabilities down to multiples of $2^{-b_{\mathrm{prec}}}$, keeping the last value equal to one.
Since there are at most $2\kappa u+1$ weights and the central weight is one, the two rounding steps cost $O(\kappa u\,2^{-b_{\mathrm{prec}}})$ per entry.
Choosing $b_{\mathrm{prec}}=\kappa+O(\log(a_*\kappa u))$ sufficiently large bounds this cost by $2^{-\kappa}/a_*$.
The total error is at most $3a_*g_0+2^{-\kappa}\le\epsilon_{\mathrm{sam}}$.

\section{A precision bound in terms of the data register}\label{app:precision}

The proof of \cref{lem:weighted} uses the decoded moments only through their weighted sum in \cref{eq:no}.
For the rounded circuit-history score, we reduce the contribution of the moment correction to this bound from $B_0 2^s\delta_0$ to $B_0\poly(\ndata,T,M)2^{\ndata/2}\delta_0$.
The separate error from finite mask sampling remains $B_0\epsilon_{\mathrm{mask}}$.
For Gaussian keys, this relaxes the condition on $\kappa^\beta$ in \cref{eq:gauss-choice} to $\kappa^\beta\ge\ndata+2l$.
The setup, proof format and acceptance predicate stay the same.

The factor $2^s$ in \cref{eq:correction} comes from correcting all stabilizer projectors at once.
For the score bound, it suffices to correct the conditional operators used in the propagation argument.
At each gate, we fix the clock bits outside its support and bound the correlations with the auxiliary registers.
The remaining operators have dimension $D\le2^{\ndata+5}$, and the loss in the norm estimate scales as $\sqrt D$.

We work directly with the moments $m_P$ for ideal masks in \cref{eq:moments}.
Extend $\Lambda(P)=m_P$ linearly and set $p=\Lambda(I)$ and $\delta=\delta_0$.
By \cref{lem:moments}, each commuting Pauli family has a nonnegative measure matching $\Lambda$ to error $\delta$ on all signed products, including the identity.
The measure may depend on the family.

\subsection{An operator norm estimate for approximate moments}\label{app:approx}

We extend \cref{lem:norm} to approximate moments, with an error that depends on the conditioning weight $W$ and the dimension of the remaining register $R$.

\begin{lemma}\label{lem:approx}
Let $W$ be a positive semidefinite operator in the span of a commuting Pauli group on qubits disjoint from a register $R$ of dimension $D$.
Define $A$ on $R$ by $\Tr(AB)=\Lambda(W\otimes B)$ for all operators $B$ on $R$.
Then
\begin{align}\label{eq:approx}
    \|A\|_\infty&\le \frac52\Tr A+640\sqrt{D}\,\ell_1(W)\delta.
\end{align}
\end{lemma}

\begin{proof}
We use two nonnegative tests to bound $F=\bra{\psi}A\ket{\psi}$ for any unit vector $\ket{\psi}$ on $R$.
For a uniform stabilizer state $\ket{b}$, put $x_b=|\braket{b}{\psi}|^2$ and $f_b=(D+1)x_b-1$.
The tests $f_b^2$ and $(f_b-2)^2$ give the lower and upper bounds on $F$, respectively.

Averaging over stabilizer bases limits the error in either test.
For a uniform maximal commuting Pauli space with eigenbasis $\calB$, set $G_{\calB}=\sum_{b\in\calB}g_b\ketbra{b}{b}$ with $g_b\ge0$.
Parseval's identity on the $D$ commuting Paulis and Cauchy--Schwarz give $\ell_1(G_{\calB})\le\sqrt{\sum_b g_b^2}$.
Both $W$ and $G_{\calB}$ have nonnegative values in their joint context.
Using its measure and averaging over bases gives
\begin{align}\label{eq:basis}
    \bbE_{\calB}\Tr(A G_{\calB}) &\ge -\ell_1(W)\delta\sqrt{D\bbE_b g_b^2}.
\end{align}
Here, we used Cauchy--Schwarz and the uniform marginal on stabilizer states.

Both tests are quadratic in $x_b$, so we need a bound on $\bbE_b x_b^4$ to control the error in \cref{eq:basis}.
Kueng, Zhu and Gross~\cite[Lemma~6]{KZG16} used the fourth moment of Clifford orbits~\cite{ZKGG16} to show that
\begin{align}\label{eq:fourth}
    D^4\bbE_b x_b^4&\le \frac{30D^3}{(D+1)(D+2)(D+4)}\le30.
\end{align}
Thus, both choices of $g_b$ satisfy $\bbE_b g_b^2\le8(16\cdot30+81)<400^2$ by $(a+b)^4\le8(a^4+b^4)$.

The stabilizer $3$-design identity converts \cref{eq:basis} into two inequalities for $F$.
Write $t=\Tr A$, $d=D/(D+2)$ and $u=\sqrt{D}\,\ell_1(W)\delta$.
The left side of \cref{eq:basis} is $D\bbE_b[g_b\bra{b}A\ket{b}]$.
Contracting \cref{eq:design} with $A$ gives $D\bbE_b[f_b\bra{b}A\ket{b}]=F$ and $D\bbE_b[f_b^2\bra{b}A\ket{b}]=d(t+2F)$ for arbitrary Hermitian $A$.
Substitution gives
\begin{align}\label{eq:tests}
    d(t+2F)&\ge -400u,\qquad d(t+2F)-4F+4t\ge -400u.
\end{align}
Since $1/3\le d\le1$, we obtain $-F\le t/2+600u$ and $F\le[(d+4)t+400u]/(4-2d)$.
The moment bound on $W$ gives $t\ge-\ell_1(W)\delta\ge-u$.
Using this when $t<0$ yields $|F|\le(5/2)t+640u$.
Taking the supremum proves \cref{eq:approx}.
\end{proof}

We verify the third moment in \cref{eq:design} directly on Pauli triples.
Partial trace gives the lower moments, and $D=1$ is immediate.
For $D>1$, sample a uniform maximal commuting label space and a uniform joint eigenvector.
By symplectic basis extension, a nonzero label occurs with probability $(D-1)/(D^2-1)=1/(D+1)$.
Given this label, a second independent commuting label, when one exists, occurs with probability $(D-2)/(D^2/2-2)=1/(D/2+1)$.

Averaging over eigenvectors gives zero unless the labels sum to zero.
Three identities give one and a repeated nonidentity Pauli with one identity gives $1/(D+1)$.
Distinct nonzero labels summing to zero give zero for an anticommuting pair and the product sign divided by $(D+1)(D/2+1)$ otherwise.
In \cref{eq:design}, each cycle contributes the trace of its Pauli product.
The two three-cycles cancel for anticommuting triples and agree for commuting triples, giving the same values.

Conditioning on a single Pauli outcome gives a direct proof of \cref{eq:fourth}.
For $D>1$, choose a uniform nonidentity Pauli $P$, a fair sign and a uniform stabilizer state in the chosen eigenspace.
The result is uniform since each stabilizer state belongs to $D-1$ such eigenspaces.
A Clifford change of basis maps the nonidentity factors of $P$ to $Z$ and collects their parity on one qubit by controlled-NOT gates.
The conditional ensemble is therefore a stabilizer ensemble in dimension $D/2$ with one fixed bit.

The two projections of $\ket{\psi}$ reduce the fourth-moment estimate to dimension $D/2$.
The squared norms are $(1\pm a_P)/2$ for $a_P=\bra{\psi}P\ket{\psi}$.
Apply the worst bound in that dimension to each normalized nonzero projection.
Zero projections contribute zero.
Averaging over signs bounds the growth factor by
\begin{align}\label{eq:recurse}
    \bbE_P[1+6a_P^2+a_P^4]&\le 1+\frac7{D+1}.
\end{align}
Here, $|a_P|\le1$ and Pauli orthogonality gives $\sum_{P\ne I}a_P^2=D-1$.
The rational bound in \cref{eq:fourth} is one at $D=1$ and has ratio $(D+8)/(D+1)$ between dimensions $D$ and $D/2$.
This is the factor in \cref{eq:recurse}, proving the estimate by induction.

\subsection{A common correction for the required measurements}\label{app:weights}

Propagation requires each conditional operator to have nonnegative trace and norm at most three times its trace.
We enforce both bounds simultaneously with a single reference state $\Omega$.
The error in \cref{eq:approx} scales with $\ell_1(W)$ and the added trace with $\Tr(\Omega W)$.
We seek a common polynomial bound $\ell_1(W)\le L_0\Tr(\Omega W)$.

The reference state must give appreciable weight to local tests and individual legal clock strings.
The data and auxiliary registers are independent and maximally mixed.
Independently, the clock is an equal mixture of the maximally mixed state and the uniform mixture of legal strings.
We set
\begin{align}\label{eq:repair}
    D_*&=2^{\ndata+5},\qquad L_0=128(T+1)(Q^2+M)(\ndata+2T+4), \nonumber\\
    \tau_{\mathrm{corr}}&=1024 L_0\sqrt{D_*}\,\delta,\qquad \Lambda'(B)=\frac{\Lambda(B)+\tau_{\mathrm{corr}}\Tr(\Omega B)}{p+\tau_{\mathrm{corr}}}.
\end{align}
If $p=\tau_{\mathrm{corr}}=0$, all context measures have zero mass, so the moments vanish and the score bound is immediate.

The correction absorbs the error in \cref{lem:approx} whenever $D\le D_*$ and $\ell_1(W)\le L_0\Tr(\Omega W)$.
The contraction $A'$ defined by $\Lambda'$ then satisfies
\begin{align}\label{eq:repaired}
    \Tr A'\ge0,\qquad \|A'\|_\infty&\le 3\Tr A'.
\end{align}
Before normalization, the added operator is positive semidefinite.
Its trace $q_W=\tau_{\mathrm{corr}}\Tr(\Omega W)$ bounds its norm and satisfies $q_W\ge1024\sqrt{D_*}\,\ell_1(W)\delta$.
Thus, $\Lambda(W)+q_W\ge0$ since $\Lambda(W)\ge-\ell_1(W)\delta$.
The error in \cref{eq:approx} is at most $3q_W/2$, so the norm before normalization is at most $\tfrac52(\Lambda(W)+q_W)$.

To apply the bound at gate $t$, we fix the clock bits outside $L_t$, which agree at times $t-1$ and $t$.
Let $\Pi$ project onto the common exterior string, allowing also its complement and the identity.
For every nonzero choice, $\Tr(\Omega\Pi)\ge1/[2(T+1)]$ and $\ell_1(\Pi)\le2$.
For the complement, some legal string differs at any specified exterior site.
Zero weights need no correction.

The clock and boundary tests relate $H_{\mathrm{diag}}(x)$ to the events used in \cref{sec:propagation}.
Each legal clock projector and the final rejecting projector have coefficient norm one and expectation at least $1/[4(T+1)]$.
Subtract from $H_{\mathrm{diag}}(x)$ separately the indicators of an illegal clock, of time zero with data different from $x0^{\ndata-n}$ and of the final time with rejecting output.
Each difference is pointwise nonnegative.
The first leaves the input penalties and the others leave the adjacent-clock penalties, giving expectation at least $1/8$ since $\ndata\ge1$ and $T\ge2$.
Their coefficient norms are at most $\ndata+2T+4$, writing the illegal indicator as the identity minus the sum of the legal projectors.
Each outcome projector of a nonidentity Pauli has coefficient norm one and expectation at least $1/4$ from the maximally mixed component.

For Bell postselection in \cref{lem:bell}, the weight $\Pi\ketbra{\Phi}{\Phi}_{L_t A_b}$ has coefficient norm at most two since the Bell projector has coefficient norm one.
Tracing against the maximally mixed copy leaves $I_{L_t}/d_t^2$, giving expectation $\Tr(\Omega\Pi)/d_t^2$.

To apply \cref{eq:swap-deviation} to the corrected moments, we need the weights $W=I-\mathrm{SWAP}_{bc}$ within each auxiliary group.
By \cref{eq:swap-pauli}, $W$ is a nonnegative function of the commuting observables $P\otimes P$.
For two registers of dimension $d_t$, the Pauli expansion and the maximally mixed auxiliary state give
\begin{align}\label{eq:swap-weight}
    \ell_1(W)&=1-\frac1{d_t}+\frac{d_t^2-1}{d_t}
       =(d_t+2)\Tr(\Omega W),\qquad \Tr(\Omega W)=1-\frac1{d_t}.
\end{align}
These weights satisfy the required bound since $d_t+2\le Q+2\le L_0$.

In the proof of \cref{lem:bell}, we condition on the signs obtained by measuring $P^{\mathsf{T}}$ on each of the $M$ auxiliary registers in a group $(t,u)$.
For $P\ne I$, the projector specifying all $M$ signs has coefficient norm one and expectation $2^{-M}$ in $\Omega$.
Correcting each such outcome separately would therefore require $L_0\ge2^M$.

We recover the correlation with $X_P$ in \cref{eq:bell-error} from a difference of squares.
For $P\ne I$ and $h\ge0$, use the weights $W=\Pi(hI\pm P_{L_t}X_P)^2$, with $X_P$ as in \cref{eq:empirical}.
At $h=0$, both weights reduce to $\Pi X_P^2$.
Since $\ell_1(X_P)\le2$, we have $\ell_1(W)\le2(h+2)^2$.
On the maximally mixed auxiliary registers, $Z_P$ has mean zero and variance $1/M$.
Averaging $W$ over these registers leaves $\Pi\bigl((hI\mp\mu_P P_{L_t})^2+I/M\bigr)$.
Since $|\mu_P|\le1$, we obtain $\Tr(\Omega W)\ge\Tr(\Omega\Pi)(1/M+(h-1)_+^2)$, where $(h-1)_+$ denotes the positive part.
For $h\le3$, use $(h+2)^2\le25$, and for $h>3$, use $(h+2)^2\le(25/4)(h-1)^2$.
For $P=I$ we have $X_P=0$.

All these weights satisfy $\ell_1(W)\le L_0\Tr(\Omega W)$.
For trivial $R$, \cref{eq:repaired} gives scalar inequalities.
The rejecting indicator and its difference from $H_{\mathrm{diag}}$ give $d_{\mathrm{diag}}=\Lambda'(H_{\mathrm{diag}}(x))\ge0$.
The Pauli projectors give $|\Lambda'(P)|\le1$, so each legal clock probability is at most one by its coefficient norm.

For each auxiliary group, we can now use the same error $\epsilon_u$ as in \cref{lem:bell}, evaluated with $\Lambda'$.
Indeed, \cref{eq:repaired} gives $\Lambda'(I-\mathrm{SWAP}_{bc})\ge0$ and $\Lambda'(X_P^2)\ge0$.
Applying $\Lambda'$ to \cref{eq:swap-deviation} and using $\Lambda'(I)=1$ gives
\begin{align}\label{eq:corrected-aux}
    0\le\sum_{P\in\calP_{d_t}}\Lambda'(X_P^2)&\le 2d_t\Lambda'\bigl(H_{\mathrm{aux}}(t,u)\bigr)+\frac{d_t(d_t-1)}{M}
        =\epsilon_u^2.
\end{align}

\subsection{Propagation with corrected moments}\label{app:corrected}

We prove $\Lambda'(S_x)\ge2G$ on NO instances by fixing the exterior clock bits before bounding each propagation block.
The two differences in \cref{sec:propagation} factor as $\Pi$ times an operator on $L_t$ and a register $R$.
For the clock probabilities $p_t$, $R$ is trivial.
For the overlaps $F_t$, $R$ contains the data outside the gate.
Since $L_t$ has at most five qubits, the remaining dimension is at most $D_*=2^{\ndata+5}$.

We need the bound in \cref{lem:bell} after projection onto $\Pi$, with $\epsilon_u$ still determined by the full auxiliary energy.
Define $D_u^\Pi$ and $T_u^\Pi$ as in \cref{lem:bell}, using $\Lambda'$ with the extra factor $\Pi$ and no further normalization.
The Bell weights give \cref{eq:repaired} for $T_u^\Pi$ by summation.

To bound $T_u^\Pi-D_u^\Pi$, we first control the contribution of each Pauli by its second moment.
For each nonidentity $P$ in \cref{eq:bell-error}, let $A_\pm$ be the contractions on $R$ of $\Pi(hI\pm P_{L_t}X_P)^2$ for $h>0$.
The complementary weights $I-\Pi$ and $(I-\Pi)X_P^2$ give $\Lambda'(\Pi)\le1$ and $\Lambda'(\Pi X_P^2)\le\Lambda'(X_P^2)$.
Hence,
\begin{align}\label{eq:squares}
    \Tr(A_++A_-) &=2h^2\Lambda'(\Pi)+2\Lambda'(\Pi X_P^2)\le2\bigl(h^2+\Lambda'(X_P^2)\bigr).
\end{align}
The contraction of $\Pi P_{L_t}X_P$ equals $(A_+-A_-)/(4h)$.
By \cref{eq:repaired,eq:squares}, its absolute trace and one third of its operator norm are at most $(h^2+\Lambda'(X_P^2))/(2h)$.
Taking the infimum over $h>0$ bounds both by $\sqrt{\Lambda'(X_P^2)}$.
Summing over $P$ with the factor $1/d_t$ as in \cref{eq:deviation} bounds both quantities for $T_u^\Pi-D_u^\Pi$ by $\bigl(\sum_P\Lambda'(X_P^2)\bigr)^{1/2}$.
By \cref{eq:corrected-aux}, this is at most $\epsilon_u$, proving \cref{eq:bell-bound} for $D_u^\Pi$.

The energy bound controls each projected range diagonal $\pi_i^\Pi=\Tr D_{u_i}^\Pi$.
Set $h_t=\Lambda'(H_t)$ and $\epsilon_t^2=\sum_{u\in\calU_t}\epsilon_u^2$ using \cref{eq:corrected-aux}.
With $\Pi=I$ and trivial $R$, each range diagonal is at least $-\epsilon_t$.
Since $\rank(H_t)<d_t$, summing gives $h_t+d_t\epsilon_t\ge\epsilon_t$ as in \cref{lem:polarization}.
Suppose $\Lambda'(S_x)\le2G$.
The energy identity in \cref{eq:aux-energy} holds with $\Lambda'$ in place of the expectation in $\rho$, so \cref{eq:energy} gives $\epsilon_t\le h_t+d_t\epsilon_t\le\alpha^2$.
In $h_t-\pi_i^\Pi$, the other $\rank(H_t)-1$ range diagonals and the complement $\pi_i^{I-\Pi}$ are each at least $-\epsilon_t$, so
\begin{align}\label{eq:projected}
    \pi_i^\Pi&\le h_t+\rank(H_t)\epsilon_t\le\alpha^2.
\end{align}
All local diagonals are at most three by \cref{eq:repaired} on $L_t$ with weight $\Pi$.
Polarization as in \cref{eq:offdiag} gives the same $24d_t\alpha$ bound on the projected transition block.

Removing the rank-one factor $\Pi$ preserves the trace norms, so the same bounds on successive differences of $p_t$ and $F_t$ hold.
The diagonal tests give $\sum_t p_t\ge1-d_{\mathrm{diag}}$ and $F_0\ge p_0-d_{\mathrm{diag}}$, yielding \cref{eq:lower} by telescoping.
After projection on the final clock string, \cref{eq:repaired} bounds the data operator in norm by three and its rejecting block by $3d_{\mathrm{diag}}$.
This gives \cref{eq:upper}, a contradiction.

Undoing the correction improves the rounded score bound in \cref{lem:weighted}.
Since $|\Lambda'(P)|\le1$, rounding lowers the corrected score by at most $G/16$, leaving at least $31G/16$.
Its absolute expectation in $\Omega$ is at most $B_0$, so \cref{eq:repair} gives
\begin{align}\label{eq:refined}
    \sum_k b_k(x)m_{P_k}&\ge \frac{31G}{16}p-B_0\tau_{\mathrm{corr}}.
\end{align}
Finite mask sampling costs a further $B_0\epsilon_{\mathrm{mask}}$.
Substituting in the proof of \cref{lem:weighted} gives \cref{eq:side} with $\epsilon_*=\zeta+\tau_{\mathrm{corr}}+\epsilon_{\mathrm{mask}}$.

For Gaussian keys, $\kappa^\beta\ge\ndata+2l$ now suffices in \cref{eq:gauss-choice}.
Summing over statements in \cref{eq:threshold} gives $2^nJ\tau_{\mathrm{corr}}\le\poly(l)2^{n+\ndata/2-\kappa^\beta}$.
Since $l=n+\lambda$, the exponent is at most $-l$.
The remaining errors are negligible after the same sum.

\subsection{Sharpness of the norm estimate}\label{app:sharpness}

The $\sqrt D$ factor in \cref{eq:approx} is necessary up to constants under the common-context moment property alone.
We construct a trace-one operator with large norm whose individual Pauli moments are close to those of the maximally mixed state.
The example concerns abstract CSS outcome laws and requires no efficient prover.

To keep nonidentity Pauli moments small, we choose labels on which each nonzero shift connects at most one unordered pair.
For $s=2j$, $K=2^j$ and $D=K^2$, identify the $s$-bit labels with pairs over $\bbF_K$ in a fixed binary basis.
We use Lindstr\"om's Sidon set $\calU=\{(x,x^3):x\in\bbF_K\}$~\cite{Lin69,CP26}.
A sum $(h,c)$ of distinct elements has $h\ne0$, and $hx^2+h^2x+h^3=c$ has at most two solutions, interchanged by adding $h$.

We obtain a large norm by scaling the off-diagonal part of a rank-one projector.
Write $\ket{u}_X=H^{\otimes s}\ket{u}$ for the $X$ basis, where $H$ is the Hadamard gate.
For $0<\theta\le K/2$, define
\begin{align}\label{eq:example}
    |\psi\rangle&=K^{-1/2}\sum_{u\in\calU}|u\rangle_X, \nonumber\\
    A&=\frac I D+\theta\left(|\psi\rangle\langle\psi|- K^{-1}\sum_{u\in\calU}|u\rangle_X{}_{X}\langle u|\right).
\end{align}
Then, $\Tr A=1$ and $\bra{\psi}A\ket{\psi}=1/D+\theta(1-1/K)$.

By the Sidon property, each shift $b\ne0$ selects at most two off-diagonal entries.
For $P(a,b)\ne I$, the moment vanishes unless $b=u+v$ for distinct $u,v\in\calU$ and $a^\top b=0$ over $\bbF_2$.
The two entries then give
\begin{align}\label{eq:example-moment}
    \Tr(A P(a,b)) &=\frac{2\theta}{K}i^{\sum_j a_j b_j}(-1)^{a^\top u}.
\end{align}
Thus, the maximally mixed outcome law witnesses the common-context property with moment error at most $\epsilon=2\theta/K$.

We can also realize the designated moments exactly by separate CSS outcome laws.
For $C=\Span\{z\}$ with $z=(b,y_{\mathrm{ref}})$, suppose $b$ comes from a distinct pair and $|y_{\mathrm{ref}}|$ is even.
Choose a uniform character of $\calC(C)$ with probability $1-\epsilon$.
With probability $\epsilon$, choose an endpoint $u$ by a fixed rule and assign
\begin{align}\label{eq:assignment}
    X^\ell\mapsto(-1)^{\ell^\top(u,0)},\qquad Z^z\mapsto(-1)^{|y_{\mathrm{ref}}|/2}.
\end{align}
Use uniform characters in every other context.
The lift sign $\sigma$ in \cref{eq:mask} cancels the second sign up to $i^{\sum_j a_jb_j}$, giving \cref{eq:example-moment} and the vanishing moments.
Shared nonidentity moments lie in $[-\epsilon,\epsilon]$ and differ by at most $2\epsilon$ across contexts.

Taking $\theta=D^{1/4}$ for $K\ge4$ gives $\epsilon=2D^{-1/4}$ and $\|A\|_\infty\ge D^{1/4}(1-1/K)$.
Since $\Tr A=1$, \cref{eq:approx} needs an additive term of order $\sqrt D\,\epsilon$ even for $W=I$.

\printbibliography[heading=bibintoc]

\end{document}